\documentclass{ieeetmlcn}
\usepackage{cite}
\usepackage{amsmath,amssymb,amsfonts}
\usepackage{algorithmic}
\usepackage{graphicx,color}
\usepackage{textcomp}
\usepackage{xcolor}
\usepackage{hyperref}
\hypersetup{hidelinks=true}
\usepackage{algorithm,algorithmic}

\usepackage{pifont} % for \ding
\usepackage{makecell}
\usepackage{booktabs}
\usepackage{subcaption}
\usepackage{multirow}
\usepackage{textgreek}
\let\IEEEclassrfoot\rfoot % ieeetmlcn.cls defines \rfoot (title-page footer rule)
\let\rfoot\relax          % let fancyhdr define its own \rfoot without error
\usepackage{fancyhdr}
\let\rfoot\IEEEclassrfoot % restore the class definition

\newcommand{\arxivdisclaimer}{This work has been submitted to the IEEE for possible publication. Copyright may be transferred without notice, after which this version may no longer be accessible.}
\fancypagestyle{plain}{\fancyhf{}\fancyhead[C]{\arxivdisclaimer}\fancyfoot[C]{\thepage}}
\def\receivedfont#1\par{\leavevmode\par}

\def\BibTeX{{\rm B\kern-.05em{\sc i\kern-.025em b}\kern-.08em
    T\kern-.1667em\lower.7ex\hbox{E}\kern-.125emX}}
\AtBeginDocument{\definecolor{tmlcncolor}{cmyk}{0.93,0.59,0.15,0.02}\definecolor{NavyBlue}{RGB}{0,86,125}}

\def\OJlogo{\vspace{-4pt}\includegraphics[height=18pt]{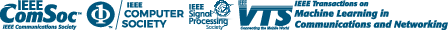}}
\def\seclogo{\vspace{10pt}\includegraphics[height=18pt]{new_logo}}

\begin{document}
%\receiveddate{XX Month, XXXX}
%\reviseddate{XX Month, XXXX}
%\accepteddate{XX Month, XXXX}
%\publisheddate{XX Month, XXXX}
%\currentdate{XX Month, XXXX}
%\doiinfo{TMLCN.2022.1234567}

\markboth{}{Author {et al.}}

\title{Reduced DM-RS Overhead in 6G NTNs with EP2D Channel Prediction}

\author{Bruno De Filippo\IEEEauthorrefmark{1} \IEEEmembership{(Member, IEEE)}, Carla Amatetti\IEEEauthorrefmark{1}\IEEEmembership{(Member, IEEE)}, and Alessandro Vanelli-Coralli\IEEEauthorrefmark{1}
\IEEEmembership{(Senior Member, IEEE)}}
\affil{Department of Electrical, Electronic, and Information Engineering (DEI), Univ. of Bologna, Bologna, Italy}
\corresp{CORRESPONDING AUTHOR: Bruno De Filippo (e-mail: bruno.defilippo@unibo.it).}

\begin{abstract}
Sixth-generation (6G) non-terrestrial networks promise ubiquitous coverage but operate under link-budget-limited spectral efficiency. While channel estimates are necessary to accurately equalize and demap data symbols, the overhead resulting from the insertion of demodulation reference signal (DM-RS) symbols in the resource grid further limits the achievable data rates. Channel prediction emerges as a key technique to reduce this overhead at the 6G air interface, allowing the transmission of pilot-free slots by tracking slot-wise channel variations through artificial intelligence algorithms. However, the spectral efficiency gains achieved by current low-complexity predictors are limited by error propagation, requiring frequent pilot transmission. This paper proposes an encoder-predictor-dual-decoder (EP2D) neural architecture that jointly refines the current-slot channel estimate and predicts the next slot's channel frequency response through a modular weight-tied backbone regardless of the number of allocated physical resource blocks (PRBs). A differentiable soft expectation-maximization operator allows the multi-slot estimation-and-prediction recursion to be unrolled, enabling end-to-end training of EP2D with reduced error propagation under a curriculum learning strategy on the unrolling depth. Three interchangeable predictor variants, based on self-attention (SA), long short-term memory, and temporal convolutional network, are evaluated through an extensive link-level Monte Carlo campaign. The EP2D-SA variant achieves a spectral-efficiency gain of $13.1\%$ at four pilotless slots, within half a percentage point of the error-free bound. These gains persist when the pre-trained model is evaluated under mismatched fading and mobility conditions, and ablation studies confirm the role of loop unrolling and weight tying in the performance gain of the proposed models. All three EP2D variants achieve an inference cost and parameter count under $40$k multiply and accumulate operations per PRB and $2$k parameters, respectively, and target the $1$~ms slot-duration inference latency constraint on representative low-power accelerators, indicating that the proposed architecture is compatible with on-board satellite deployment.
\end{abstract}


\maketitle

\section{Introduction}
\IEEEPARstart{T}{he} sixth generation (6G) of mobile networks is being designed around three-dimensional networks providing heterogeneous connectivity: terrestrial networks (TNs) are complemented by non-terrestrial networks (NTNs) through communication satellites and high-altitude platforms to deliver ubiquitous coverage, resilience, and direct-to-device access in regions where terrestrial infrastructure is underdeveloped, damaged, or absent~\cite{bib:6G}. Designing the 6G air interface taking into consideration both TN and NTN from the ground up, rather than treating them as separate systems, is a deliberate design choice: through targeted adaptations to support satellite links, a single standard can be used to communicate in both domains. Due to the long propagation distances involved in the links between user terminals and satellites, NTNs typically operate under poor link budget~\cite{bib:linkBudget6GNTN}. Furthermore, non-geostationary satellites induce time-varying propagation delays and Doppler shifts that can only be partially pre-compensated through the availability of a global navigation satellite system (GNSS) receiver~\cite{bib:6GNTN}. The residual effects that this pre-compensation cannot remove, \textit{e.g.}, a phase rotation that keeps drifting across orthogonal frequency division multiplexing (OFDM) symbols resulting from a small residual carrier frequency offset, still have to be tracked accurately enough for coherent demodulation. Doing so with conventional pilot-based estimation requires a correspondingly high density of reference signals: because the link budget is already poor, this overhead is particularly costly in NTN, directly affecting the resource budget available for data and keeping the spectral efficiency that NTN links can sustain comparatively low.

In parallel, artificial intelligence (AI) and machine learning (ML) have moved from a lateral research topic to a standardized component of the air interface itself, to the point where the term for the 6G access node, aNodeB (aNB), is speculated to be referencing the AI-native nature of the standard~\cite{bib:aNB}. The 3rd Generation Partnership Project (3GPP) has studied the use of AI/ML directly within the new radio (NR) physical layer, identifying and evaluating a small set of representative use cases for Release~18 and beyond: channel state information (CSI) feedback compression, beam management, and positioning~\cite{bib:tr38.843,bib:overviewAIRAN}. Further studies on the 6G radio (6GR) air interface have also identified in AI a key role in reducing the demodulation reference signal (DM-RS) overhead required to estimate and track the channel with conventional estimation techniques~\cite{bib:rp260983}. Unlike CSI compression or beam management, which act on quantities derived from the channel, this use case targets the channel-acquisition overhead itself, leading to different outcomes based on the considered scenario.

Channel prediction is a particularly well-suited technique for this use case in NTN. If a receiver can forecast the channel response of an upcoming slot with sufficient accuracy from past observations, it no longer needs every slot to carry its own DM-RS: pilots can be transmitted sparsely (in the limit, only once, to bootstrap the process) while subsequent slots are estimated from the prediction itself, reducing error propagation by using the data symbols that are being received anyway. Its application to NTNs offers both challenges and opportunities. On one hand, under the assumption of a full aNB implemented on board of a spaceborne node, the typical size, weight, and power (SWaP) constraints of satellite payloads pose significant limitations to the computational complexity of an AI model. On the other hand, the NTN channel is characterized by poor multipath with a short delay spread, thus simplifying the prediction task ~\cite{bib:tr38.811,bib:tr38.821}. For this reason, designing a channel predictor tailored to NTN, accurate enough to sustain long pilotless time slots, yet computationally cheap enough to run on board of a satellite, is a delicate task. From the AI perspective, this translates to the careful design of a neural network where each neuron placement matters. 

Building on our own prior work on iterative prediction for pilotless 6G NTNs, DRIFT~\cite{bib:defilippo2026drift}, this paper proposes an encoder-predictor-dual-decoder (EP2D) modular architecture that performs channel frequency response (CFR) estimation refinement and one-slot-ahead prediction. The framework presented in~\cite{bib:defilippo2026drift} considers a sequential pipeline, where the refined channel matrix is fed to the predictor: this strategy boosts the prediction accuracy, but partitions the complexity budget among the two models, therefore limiting the overall capabilities of the architecture. On the opposite, EP2D employs a shared encoder to generate a latent representation of the current channel estimate; then, it produces the refined and predicted CFRs in parallel through a predictor module and two weight-tied decoder modules, applying a multi-task learning approach. The smarter distribution of intelligence among refinement and prediction with respect to DRIFT results in improved spectral efficiencies at similar computational complexity and half the parameter count. Through standard-aware down/upsampling at the encoder/decoder and physical resource block (PRB)-level parallel prediction, we ensure that pre-trained EP2D models can operate over any number of scheduled PRBs, a limitation of our previous architecture. Furthermore, DRIFT relies on hard decisions on data symbols to obtain channel updates in absence of DM-RS, blocking multi-slot gradient backpropagation on the one hand, and introducing quantized errors on the channel matrix unseen during training on the other. We directly address this including in our architecture a differentiable soft expectation-maximization refinement step: this allows us to incorporate data-aided feedback on the propagation channel while also enabling end-to-end training with multi-slot loop unrolling, limiting the amplification of prediction errors in the loop.

The rest of the paper is structured as follows. Section~\ref{sec:related} presents the state of the art on classical and deep-learning channel prediction, focusing both on TN-specific and NTN-specific algorithms, and details the gap this paper closes with respect to it. Section~\ref{sec:systemModel} formalizes the system model and the iterative estimation-and-prediction multi-slot loop. Section~\ref{sec:architecture} details the EP2D architecture and three interchangeable predictor variants. Section~\ref{sec:training} describes the training procedure, including loop-unrolling and curriculum learning. Section~\ref{sec:results} presents the results of a thorough link-level numerical simulation campaign assessing prediction accuracy, achieved block error rate (BLER), and spectral efficiency (SE) gains over a typical estimation-based system. We carry out an analysis of the EP2D models' generalization capabilities (under fading, mobility, and allocated PRB mismatch with respect to the training dataset) and ablation studies on the effects of the unroll depth and weight tying on link-level metrics. We close this Section with an assessment of the computational complexity and inference latency of the proposed and benchmark predictors, showing that AI-based predictors may run in real-time with low-power AI accelerators. Finally, Section~\ref{sec:conclusion} draws the conclusions of this paper.

\section{Related Work and State of the Art}
\label{sec:related}

\subsection{Classical Model-Based Channel Prediction}
\label{subsec:classical}
Early channel predictors model the time-varying fading process with a compact parametric structure and extrapolate it forward. Autoregressive (AR) and Wiener/Kalman predictors fit a linear stochastic model, either operating on subcarriers~\cite{bib:sternad2003kalman} or, more often, on flat-fading channels in multiple-input multiple-output (MIMO) systems ~\cite{kim2021kalmanml,bib:jiang2019kalman,bib:kashyap2017kalman}. Parametric sum-of-sinusoids methods, in turn, exploit the deterministic sinusoidal structure of fading: by estimating the dominant complex exponentials (e.g., via spectral estimation) they enable reliable extrapolation of flat fading dynamics~\cite{bib:eyceoz1998deterministic,duelhallen2007fading}. These approaches are interpretable and, typically, lightweight; however, their accuracy is tied to the fidelity of the assumed model and to the precision of the estimated Doppler/parameter set. This has motivated the move toward data-driven predictors capable of learning richer channel dynamics.
 
\subsection{Deep Learning Channel Prediction in Terrestrial Networks}
\label{subsec:tn}
\begin{table*}[!t]
    \centering
    \caption{Positioning of the proposed EP2D framework with respect to representative related works.
    A check (\ding{51}) indicates the feature is a focus of the work; a dash (--) indicates it is outside its scope.}
    \label{tab:gap}
    \renewcommand{\arraystretch}{1.25}
    \setlength{\tabcolsep}{4pt}
    \begin{tabular}{l c c c c c c c c c}
        \toprule
        \textbf{Work} &
        \makecell{Recursive\\prediction} &
        \makecell{OFDM\\2-D CFR} &
        \makecell{Data-aided\\refinement} &
        \makecell{Multiple\\data-only\\slots} &
        \makecell{Weight-tied\\shared\\backbone} &
        \makecell{Loop-unrolled\\training} &
        \makecell{PRB-agnostic} &
        \makecell{NTN\\scenario} &
        \makecell{Link-level\\evaluations} \\
        \midrule
        Classical~\cite{bib:eyceoz1998deterministic,duelhallen2007fading}      & \ding{51} & --        & --        & --        & --        & --        & --        & --       & --        \\
        RNN/LSTM~\cite{jiang2020deeplearning,jiang2020lstm}        & \ding{51} & -- & --        & --        & --        & --        & --        & --       & --        \\
        Transformer~\cite{jiang2022transformer}                   & \ding{51} & \ding{51} & --        & --        & --        & --        & --        & --        & \ding{51} \\
        Decision-directed RNN~\cite{mattu2022deepchannel}                     & \ding{51} & --        & \ding{51} & \ding{51} & --        & --        & --        & --        & \ding{51} \\
        LEO LSTM CSI~\cite{bib:SCP}                          & \ding{51} & --        & --        & --        & --        & --        & --        & \ding{51} & --        \\
        TFformer LEO CFR~\cite{bib:TFformer_pred}                        & \ding{51} & \ding{51} & --        & --        & --        & --        & --        & \ding{51} & --        \\
        TCN/CNN-LSTM~\cite{bib:commStd_NOMApred,bib:JWCN_pred} & --        & \ding{51} &  \ding{51}   &--       & --        & --        & --        & \ding{51} & \ding{51} \\
        DRIFT ~\cite{bib:defilippo2026drift}                      & \ding{51} & \ding{51} & \ding{51} & \ding{51} & --        & --        & --        & \ding{51} & \ding{51} \\
        \textbf{EP2D (This work)}                                & \ding{51} & \ding{51} & \ding{51} & \ding{51} & \ding{51} & \ding{51} & \ding{51} & \ding{51} & \ding{51} \\
        \bottomrule
    \end{tabular}
\end{table*}
Deep learning (DL) predictors relax the linear/parametric assumptions of classical methods by learning channel evolution directly from data. Foundational works by Jiang and Schotten have demonstrated that recurrent architectures, such as recurrent neural networks (RNNs) and long short-term memory (LSTM), predict fading reliably in both the time and frequency domains and outperform Kalman- and AR-based baselines across a range of Dopplers~\cite{jiang2019overview,jiang2020deeplearning,jiang2020lstm}. Attention-based predictors subsequently improved long-horizon accuracy through parallel multi-step prediction, making moderate mobility effectively negligible in MIMO systems~\cite{jiang2022transformer}. Hybrid architectures have also been proposed, \textit{e.g.}, fusing learned prediction with Bayesian filtering~\cite{kim2021kalmanml}. While previous works investigate channel prediction in general,~\cite{mattu2022deepchannel} focuses on pilot overhead reduction, training an RNN to predict single-tap channel coefficients up to 100 samples in the future. A few recent frameworks have also tackled pilot reduction in OFDM systems in frequency-selective fading channels through transformer-based pilot-to-prediction models considering the prediction of the CFR in single-input single-output (SISO) systems~\cite{bib:transformerPilotToPred} and the joint spatial-temporal prediction of MIMO channels in multi-antenna systems~\cite{bib:transformerPilotToPredMIMO}. Online learning frameworks have also been developed to increase predictors' robustness to distribution shifts when users move in heterogeneous network conditions~\cite{bib:predictionContinualLearning}. These methods confirm the value of predictive priors for estimation; however, their computational complexity is typically unbearable for satellite payloads. For this reason, predictors tailored to NTNs need to be developed.

\subsection{Deep Learning Channel Prediction in Non-Terrestrial Networks}
\label{subsec:ntn}
NTN links exhibit large and rapidly varying Doppler together with long propagation delays, which together make channel aging a critical problem. DL-based prediction has therefore attracted growing attention for low-Earth-orbit (LEO) systems, particularly for multi-antenna satellites, where the beamformer needs to accurately match the channel. LSTM predictors mitigate channel aging by forecasting CSI from outdated observations~\cite{bib:channelAgingSat,bib:SCP}. Convolutional neural network (CNN)-LSTM models have been applied to downlink prediction and beamforming~\cite{bib:upToDown}, also considering the joint design of predictor and precoder under high Doppler and long delay~\cite{bib:jointPredictionPrecoding}. Attention-based models have been shown to be able to forecast time series of CFR matrices in multi-antenna LEO links with state-of-the-art accuracy at the cost of substantial inference complexity (\textit{e.g.}, in excess of $100$M floating point operations)~\cite{bib:TFformer_pred}. These works establish the relevance of DL prediction for the NTN regime; they typically target the CSI used for beamforming/precoding, but tend to prioritise prediction accuracy over computational cost.
Our own prior works introduced DL-based prediction of the OFDM CFR for 6G NTN at the physical layer, alternating pilot-full slots with pilotless slots to reduce the pilot overhead. In~\cite{bib:icmlcn_pred,bib:commStd_NOMApred,bib:JWCN_pred} we predicted the upcoming CFR matrix with a convolutional encoder-decoder, a temporal convolutional network (TCN), and a hybrid CNN-LSTM. In these works, we analysed the effective throughput resulting from equalization with the predicted CFR, emphasizing that the evaluation of channel predictors should be guided by their impact on link-level metrics and not only by their accuracy. We further extended the framework with Data-driven
Refinement and Iterative Forecast for wireless channel Tracking (DRIFT)~\cite{bib:defilippo2026drift}, introducing a channel refinement step to guide improved channel estimates into the predictor and achieve iterative multi-step prediction, using fewer than $200$k multiply and accumulate (MAC) operations and achieving close to $12\%$ of spectral-efficiency gain over a pilot-based baseline.

\subsection{Contributions}
\label{subsec:positioning}
Table~\ref{tab:gap} summarizes this paper's positioning against the most relevant related works. Building on our previous work~\cite{bib:defilippo2026drift}, the present contribution advances the design of CFR predictors along three axes:
\begin{enumerate}
    \item We design a lightweight \emph{encoder-predictor-dual-decoder} architecture for channel prediction and refinement that is agnostic to the number of allocated PRBs. Such structure makes the EP2D architecture fundamentally modular: since the predictor variants share the same encoder, decoder, and training procedure, their performance can be directly compared. Furthermore, the PRB-agnostic processing enables training on small PRB allocations while maintaining accuracy over larger bandwidths.
    \item We tie the weights of the two identical decoders, one refining the current CFR and the other generating the predicted CFR. Besides halving the decoder parameters at no additional inference cost, this constrains the predicted latents to the encoder's latent space, reducing the BLER at the farthest predicted slot by a factor of two with respect to untied decoders.
    \item We employ a \emph{differentiable soft expectation-maximization} (EM) operator that replaces the hard-decision data-aided estimate of~\cite{bib:defilippo2026drift} (which blocks gradients and restricts training to a single refinement/prediction step), allowing backpropagation of gradients through multiple slots during training. This enables training through loop unrolling, which can substantially reduce error propagation when multi-slot prediction is achieved iteratively.
\end{enumerate}
Through these advancements, we reach higher link-level performance and improved robustness with respect to DRIFT, at comparable or lower MACs and about half the trainable parameters.

\section{System model}
\label{sec:systemModel}

We consider an aNB on board of a LEO satellite providing coverage to a set of user equipments (UEs) in a rural area on ground, where the TN segment is not available. As in our previous work~\cite{bib:defilippo2026drift}, the UE is assumed to be able to pre-compensate the deterministic Doppler and delay components induced by the satellite mobility through a GNSS receiver, so that only a residual frequency synchronization error affects the link; this residual error is modeled explicitly, together with the rest of the channel, in the next Section. 

\subsection{Transmitter and Channel Model}
\label{subsec:tx}
\begin{figure*}[t]
    \centering
    \includegraphics[width=0.95\textwidth]{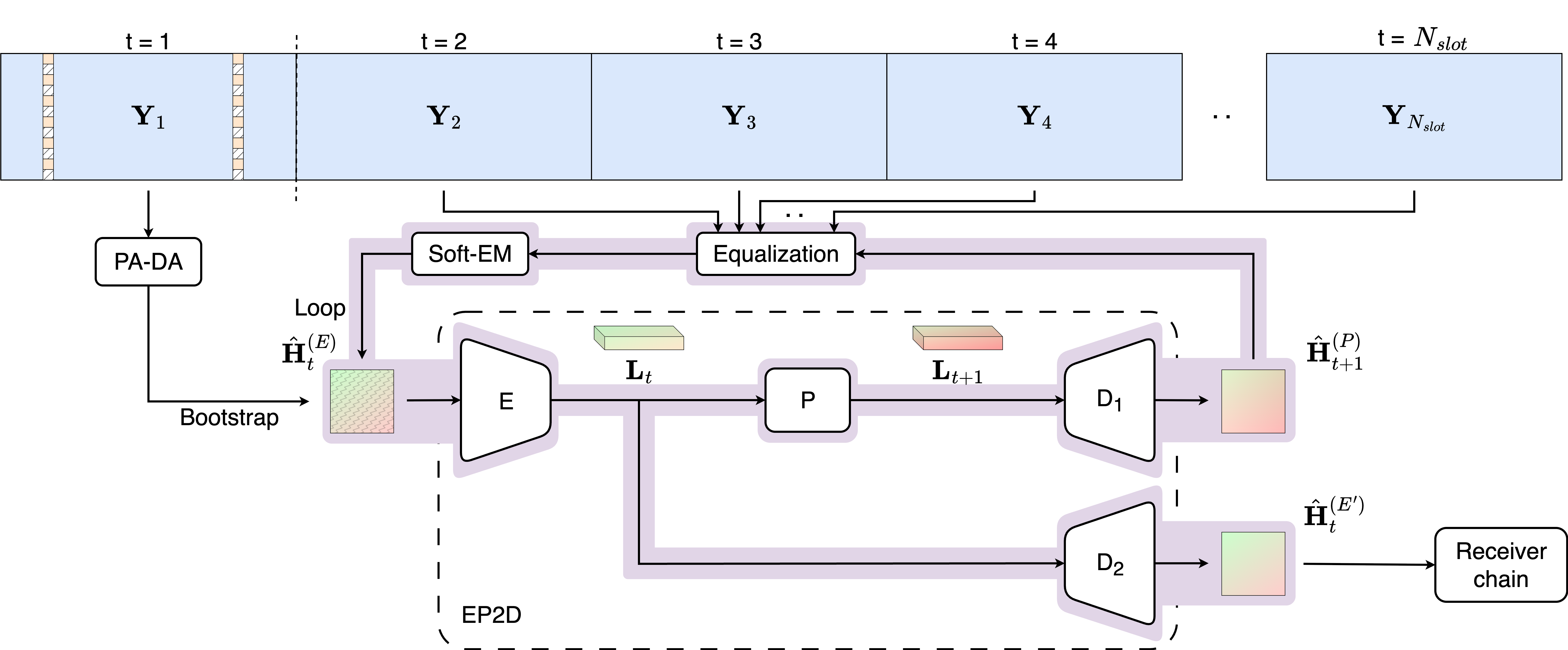}
    \caption{Slot structure and proposed receiver. Blue elements in the resource grid $\mathbf{Y}_t$ represent data resource elements. Yellow and white hatched squares at slot 1 represent DM-RS and null resource elements, respectively, for the pilot configuration of Section~\ref{sec:results}. Purple shade shows the flow of the iterative pilotless estimation-and-prediction loop.}
    \label{fig:receiver}
\end{figure*}
Focusing on the uplink, the UE employs a cyclic-prefix OFDM (CP-OFDM) waveform with subcarrier spacing $\Delta f$. The transmitter chain comprises low-density parity-check (LDPC) channel encoding at rate $R_c$, bit interleaving, and unit-average-power $M$-ary quadrature amplitude modulation (QAM) mapping of the data bits. Let $N_{SC} = N_{SC}^{PRB}N_{PRB}$ denote the number of subcarriers allocated to the UE over $N_{PRB}$ PRBs, where each PRB is composed of $N_{SC}^{PRB}$ subcarriers, and let $N_{sym}^{slot}$ be the number of OFDM symbols per slot. The transmitted resource grid in slot $t$ is:
\begin{equation}
    \mathbf{X}_t \in \mathbb{C}^{N_{SC}\times N_{sym}^{slot}}.
    \label{eq:txgrid}
\end{equation}
We follow the same slot design employed in~\cite{bib:defilippo2026drift}. In particular, with reference to Figure~\ref{fig:receiver}, only the first slot ($t=1$) carries DM-RS symbols to bootstrap the recursive estimation-and-prediction loop described in Section~\ref{sec:systemModel}-\ref{subsec:loop}. Pilots are unit-average-power quadrature phase shift keying (QPSK) symbols ($M_\pi=4$) inserted at the OFDM symbol indices $\mathcal{I}_\pi\subseteq\{1,\dots,N_{sym}^{slot}\}$ over the subcarrier set $\mathcal{S}_\pi\subseteq\{1,\dots,N_{SC}\}$, yielding the pilot resource-element (RE) set $\mathcal{P}=\mathcal{S}_\pi\times\mathcal{I}_\pi$. On the pilot OFDM symbols, the subcarriers in $\mathcal{S}_\varnothing\subseteq\{1,\dots,N_{SC}\}\setminus\mathcal{S}_\pi$ are left empty, yielding the null RE set $\mathcal{N}=\mathcal{S}_\varnothing\times\mathcal{I}_\pi$, while the remaining subcarriers carry data symbols. To preserve the average OFDM-symbol transmit power, the pilot amplitude is boosted by $\beta_\pi=\sqrt{(|\mathcal{S}_\pi|+|\mathcal{S}_\varnothing|)/|\mathcal{S}_\pi|}$. All remaining REs of slot $1$, forming the data RE set $\mathcal{D}_1$, and the entirety of slots $2,\dots,N_{slot}$ carry only data symbols, with separate LDPC codewords rate-matched to the RE budget available in the corresponding slot. The specific pilot configuration considered in this work is detailed in Section~\ref{sec:results}.

The time-varying, frequency-selective NTN channel is modeled as a tapped-delay-line (TDL) impulse response with $L$ paths, with the $l$-th path having delay $\tau_l$ and time-varying complex gain $a_l(t)$ drawn according to the chosen NTN-TDL power-delay profile and Doppler spread~\cite{bib:tr38.811,bib:tr38.821}. The residual frequency synchronization error left after GNSS-aided pre-compensation is modeled as a carrier frequency offset (CFO) $\xi\sim\mathcal{N}(0,\sigma_f^2)$, which introduces a common time-varying phase rotation on top of the multipath response:
\begin{equation}
    h(t,\tau) = e^{j2\pi\xi t}\sum_{l=1}^{L} a_l(t)\,\delta(\tau-\tau_l).
    \label{eq:cir}
\end{equation}
Sampling~\eqref{eq:cir} at the time instant $t_n$ of the $n$-th OFDM symbol and applying the direct Fourier transform gives the CFR seen by the $k$-th subcarrier of slot $t$,
\begin{multline}
    (\mathbf{H}_t)_{k,n} = \int h(t_n,\tau)\,e^{-j2\pi k\Delta f\tau}\,d\tau \\
    = e^{j2\pi\xi t_n}\sum_{l=1}^{L} a_l(t_n)\,e^{-j2\pi k\Delta f\tau_l}.
    \label{eq:cfr}
\end{multline}
Under the assumption that $\xi$ is small compared to $\Delta f$, intercarrier leakage caused by the CFO is negligible, and~\eqref{eq:cfr} reduces to a single multiplicative term per resource element, so that the received grid in slot $t$ follows the typical frequency-domain channel model
\begin{equation}
    \mathbf{Y}_t = \mathbf{H}_t \odot \mathbf{X}_t + \mathbf{W}_t,
    \label{eq:rxgrid}
\end{equation}
where $\mathbf{H}_t \in \mathbb{C}^{N_{SC}\times N_{sym}^{slot}}$, with entries given by~\eqref{eq:cfr}, is the CFR in slot $t$, $\odot$ denotes the Hadamard product, and $(\mathbf{W}_t)_{k,n}\sim\mathcal{CN}(0,N_0)$ represents additive white Gaussian noise (AWGN) with power spectral density $N_0$, \textit{i.e.}, with variance $N_0/2$ per real dimension.

\subsection{Receiver: Iterative Pilotless Estimation-and-Prediction Loop}
\label{subsec:loop}
During each slot, pilot-aided estimation is replaced with a single neural network $f_{EP2D}(\cdot;\boldsymbol\theta)$ that jointly refines the current slot's data-aided channel estimate and predicts the CFR of the next slot, as illustrated in Fig.~\ref{fig:receiver}:
\begin{equation}
    \big(\hat{\mathbf{H}}_t^{(E')},\, \hat{\mathbf{H}}_{t+1}^{(P)}\big) = f_{EP2D}\big(\hat{\mathbf{H}}_t^{(E)};\boldsymbol\theta\big),
    \label{eq:network}
\end{equation}
where $\hat{\mathbf{H}}_t^{(E)}$ is a data-aided estimate of $\mathbf{H}_t$ formed by the receiver before the $t$-th application of $f_{EP2D}(\cdot;\boldsymbol\theta)$ as described in the following Sections, $\hat{\mathbf{H}}_t^{(E')}$ is the corresponding refined estimate used to equalize and decode slot $t$, and $\hat{\mathbf{H}}_{t+1}^{(P)}$ is the predicted CFR for slot $t+1$. The internal architecture used to instantiate $f_{EP2D}(\cdot;\boldsymbol\theta)$ is detailed in Section~\ref{sec:architecture}. Equalization and demodulation at slot $t$ use the minimum mean square error (MMSE) criterion,
\begin{equation}
    \hat{\mathbf{X}}_t = \frac{(\hat{\mathbf{H}}_t^{(E')})^{*}}{\big|\hat{\mathbf{H}}_t^{(E')}\big|^2+N_0}\odot \mathbf{Y}_t.
    \label{eq:equalization}
\end{equation}

\subsection{Bootstrap: Pilot- and Data-Aided Estimation}
\label{subsec:bootstrap}
During the first slot, a conventional least-squares (LS) estimate $\hat{\mathbf{H}}_1^{(LS)}=(\mathbf{X}_1)^{-1}_{\mathcal{P}}(\mathbf{Y}_1)_{\mathcal{P}}$ is first formed on the pilot REs and then interpolated over the grid:
\begin{equation}
    \hat{\mathbf{H}}_1^{(E,PA)} =
    \begin{cases}
        \mathrm{Rep}_t\Big[\mathrm{Interp}_f\big[\hat{\mathbf{H}}_1^{(LS)}\big]\Big], & \lvert\mathcal{I}_\pi\rvert=1, \\
        \mathrm{Interp}_t\Big[\mathrm{Interp}_f\big[\hat{\mathbf{H}}_1^{(LS)}\big]\Big], & \lvert\mathcal{I}_\pi\rvert\geq 2,
    \end{cases}
    \label{eq:pa_estimate}
\end{equation}
where $\mathrm{Interp}_f[\cdot]$ denotes spline interpolation in frequency across the pilot subcarriers $\mathcal{S}_\pi$, performed independently on each pilot OFDM symbol, $\mathrm{Interp}_t[\cdot]$ denotes linear interpolation in time, and $\mathrm{Rep}_t[\cdot]$ repeats the single pilot OFDM symbol over the whole slot.
Equalizing slot $1$ with $\hat{\mathbf{H}}_1^{(E,PA)}$ via~\eqref{eq:equalization}, we obtain an initial equalized resource grid $\hat{\mathbf{X}}_1^0$. Performing a hard decision on every received symbol (pilot and data alike), $\check{\mathbf{X}}_1 = \mathcal{Q}_M(\hat{\mathbf{X}}_1^0)$, yields a data-aided reference signal that is used, jointly with the pilots, to re-estimate the channel in a pilot-and-data-aided (PA-DA) estimation fashion:
\begin{equation}
    \hat{\mathbf{H}}_1^{(E)} = \mathrm{Interp}_f\Big[(\check{\mathbf{X}}_1)^{-1}_{\mathcal{R}}(\mathbf{Y}_1)_{\mathcal{R}}\Big], \quad \mathcal{R}=\mathcal{P}\cup\mathcal{D}_1,
    \label{eq:da_estimate}
\end{equation}
with $\mathcal{D}_1$ the data RE set of slot $1$ defined in Section~\ref{sec:systemModel}-\ref{subsec:tx}. This refinement injects information on the estimation accuracy from the received data symbols into the bootstrap estimate. While the non-differentiable decision $\mathcal{Q}_M(\cdot)$ is acceptable here because~\eqref{eq:da_estimate} executes only during the first slot, performing the same operation in subsequent slots would block backpropagation across slots. For this reason, a differentiable alternative is needed for $t\geq 2$.

\subsection{Differentiable Soft-EM Refinement for Pilotless Slots ($t\geq 2$)}
\label{subsec:softem}
For slots $t\geq 2$, no pilots are available. One option, as done in~\cite{bib:defilippo2026drift}, is to apply the bootstrap processing chain using the predicted CFR $\hat{\mathbf{H}}_{t}^{(P)}$ obtained during slot $t-1$ instead of the now unavailable pilot-aided channel estimate; however, this forces $f_{EP2D}(\cdot;\boldsymbol\theta)$ to be trained on the subsequent slot's prediction only, thus increasing the risk of error propagation. This is particularly important because, intuitively, the prediction accuracy decreases across time, introducing a mismatch in the input data distribution as the multi-slot prediction carries forward~\cite{bib:JWCN_pred}. Therefore, we replace the hard decision with a differentiable per-RE soft-EM operator that plays the same role, \textit{i.e.}, using received data symbols to update the most recent prediction with updated information from the channel. It is worth noting that re-encoding the LDPC-decoded bits and mapping them back onto $M$-QAM symbols would likely provide more reliable reference symbols and, thus, further reduce error propagation. However, this would place LDPC decoding in the estimation-and-prediction loop: the resulting processing delay could exceed the slot duration, resulting in the predicted CFR not being available in time to equalize the upcoming slot, and the delay would accumulate from slot to slot. Moreover, re-encoding would introduce a non-differentiable operation in the loop, thus preventing its unrolled training.

Each RE of slot $t$ is first equalized with the predicted CFR obtained during the previous slot $\hat{\mathbf{H}}_{t}^{(P)}$:
\begin{equation}\label{eq:softem_z}
    \big(\mathbf{Z}_{t}\big)_{k,n} = \frac{(\mathbf{Y}_t)_{k,n}\,(\hat{\mathbf{H}}_t^{(P)})^{*}_{k,n}}{\big|(\hat{\mathbf{H}}_t^{(P)})_{k,n}\big|^2+\epsilon},
\end{equation}
with $\epsilon=10^{-6}$ a regularization constant to numerically ensure the denominator is not null. We then assign a reliability score $\big(\boldsymbol\rho_{t}\big)_{k,n}$ to each equalized RE $\big(\mathbf{Z}_{t}\big)_{k,n}$ defined as its post-equalization SNR, \textit{i.e.}, under the assumption that $\hat{\mathbf{H}}_{t}^{(P)}$ coincides with the true CFR:
\begin{equation}\label{eq:softem_snr}
    \big(\boldsymbol\rho_{t}\big)_{k,n} = \frac{\big|(\hat{\mathbf{H}}_t^{(P)})_{k,n}\big|^2}{N_0}.
\end{equation}
Exploiting the fact that a Gray-mapped square-$M$-QAM symbol is the Cartesian product of two independent $\sqrt{M}$-ary pulse amplitude modulation (PAM) levels on the in-phase (I) and quadrature (Q) axes, the joint $M$-point posterior factorizes into two independent $\sqrt{M}$-point posteriors, and the expectation (E) step of a soft-decision EM iteration reduces to two per-axis soft-symbol estimates:
\begin{multline}
    \big(\boldsymbol\Xi_{t}^{(\cdot)}\big)_{k,n} = \mathbb{E}\big[a^{(\cdot)} \mid \big(\mathbf{Z}_{t}^{(\cdot)}\big)_{k,n}\big] \\
    = \frac{\sum_{\alpha\in\mathcal{A}_M} \alpha\,\exp\!\big(-\big(\boldsymbol\rho_{t}\big)_{k,n}\big(\big(\mathbf{Z}_{t}^{(\cdot)}\big)_{k,n}-\alpha\big)^2\big)}{\sum_{\alpha\in\mathcal{A}_M} \exp\!\big(-\big(\boldsymbol\rho_{t}\big)_{k,n}\big(\big(\mathbf{Z}_{t}^{(\cdot)}\big)_{k,n}-\alpha\big)^2\big)},
    \label{eq:softem_estep}
\end{multline}
where the equation is evaluated for $(\cdot)\in\{I,Q\}$, with $\mathcal{A}_M=\{\alpha_1,\dots,\alpha_{\sqrt M}\}$ being the uniformly-spaced PAM level set of one axis of the unit-average-power $M$-QAM constellation. In the same way, we compute the per-axis posterior second moments $\big(\boldsymbol\Omega_{t}^{(\cdot)}\big)_{k,n}=\mathbb{E}\big[(a^{(\cdot)})^2 \mid \big(\mathbf{Z}_{t}^{(\cdot)}\big)_{k,n}\big]$, obtained by replacing $\alpha$ with $\alpha^2$ in the numerator of~\eqref{eq:softem_estep}. The resulting soft symbols $\hat{\boldsymbol\Xi}_{t}=\boldsymbol\Xi_{t}^{(I)}+j\boldsymbol\Xi_{t}^{(Q)}$, which cover the entire resource grid, are then used as virtual reference symbols in the LS maximization (M) step,
\begin{equation}
    \Big(\hat{\mathbf{H}}_t^{(E)}\Big)_{k,n} = \frac{\big(\mathbf{Y}_{t}\big)_{k,n}\,\big(\hat{\boldsymbol\Xi}_{t}\big)_{k,n}^{*}}{\big(\boldsymbol\Omega_{t}^{(I)}\big)_{k,n}+\big(\boldsymbol\Omega_{t}^{(Q)}\big)_{k,n}}.
    \label{eq:softem_mstep}
\end{equation}
This formulation is the soft-decision analogue of~\eqref{eq:da_estimate}, with the hard decision operator $\mathcal{Q}_M(\cdot)$ replaced by the smooth posterior mean of~\eqref{eq:softem_estep}. Notably, the denominator of~\eqref{eq:softem_mstep} is bounded below by $2\min_{\alpha\in\mathcal{A}_M}\alpha^2>0$; for QPSK it equals $1$ for every RE. While an LMMSE-based M-step using $\hat{\mathbf{H}}_t^{(P)}$ as prior would result in improved equalization, it would require the prediction-error variance, which is unknown and slot-dependent; the regularization of the raw estimate is instead delegated to the refinement branch of $f_{EP2D}(\cdot;\boldsymbol\theta)$. Both~\eqref{eq:softem_estep} and~\eqref{eq:softem_mstep} are compositions of elementary differentiable operations, so gradients flow from $\hat{\mathbf{H}}_t^{(E)}$ back through $\big(\mathbf{Z}_{t}\big)_{k,n}$ and $\big(\boldsymbol\rho_{t}\big)_{k,n}$ to $\hat{\mathbf{H}}_t^{(P)}$, and hence to every weight of $f_{EP2D}(\cdot;\boldsymbol\theta)$ that contributed to it.

\begin{figure*}[t]
    \centering
    \includegraphics[width=0.95\textwidth]{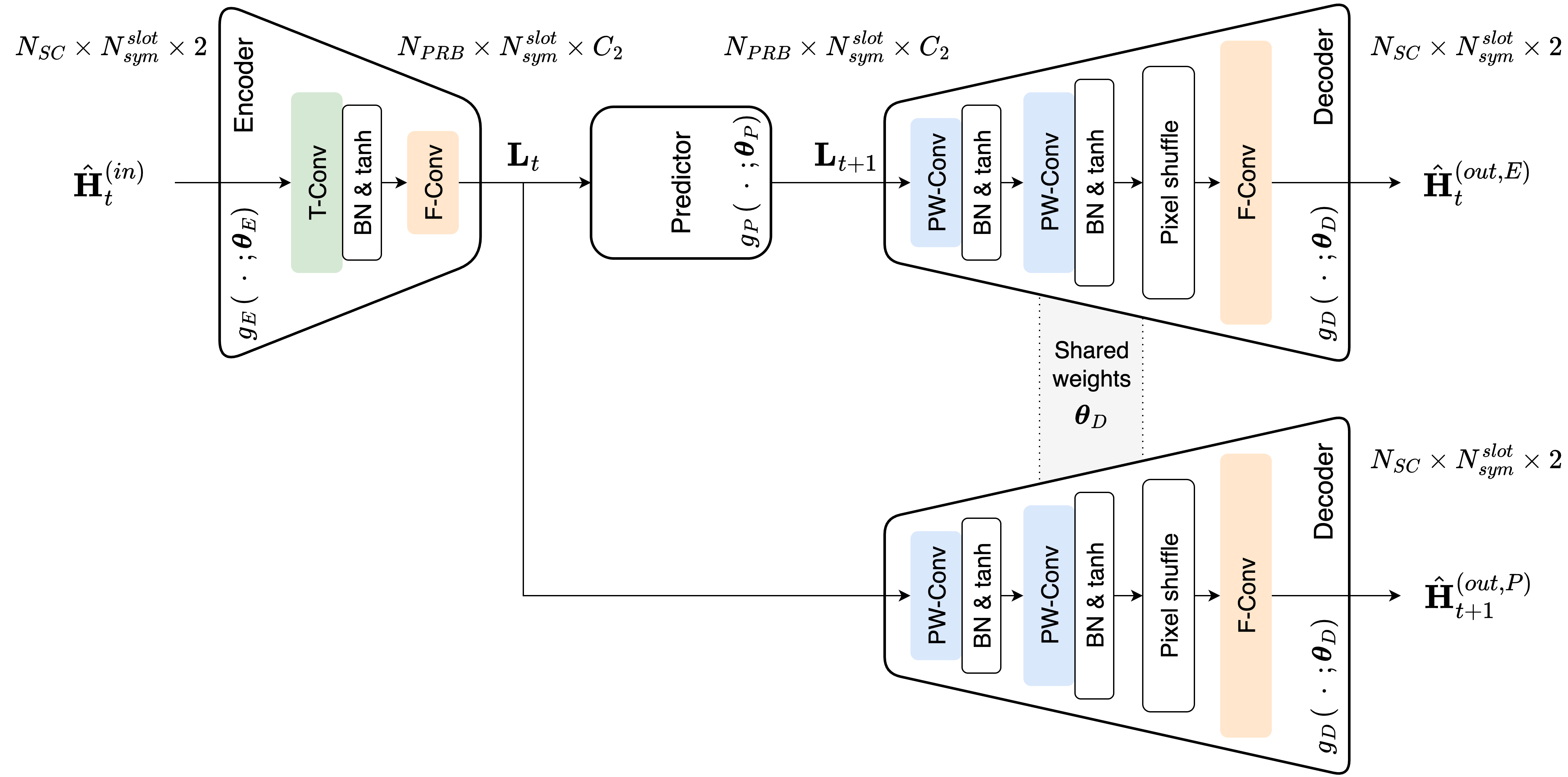}
    \caption{Overview of the proposed EP2D architecture realizing $f_{EP2D}(\cdot;\boldsymbol\theta)$.}
    \label{fig:epd_overview}
\end{figure*}

\section{Encoder-Predictor-Dual-Decoder Architecture}
\label{sec:architecture}
This section details the structure of the EP2D network $f_{EP2D}(\cdot;\boldsymbol\theta)$. As shown in Fig.~\ref{fig:epd_overview}, each EP2D variant is built from three sub-networks: an encoder $g_E(\cdot;\boldsymbol\theta_E)$, a predictor $g_P(\cdot;\boldsymbol\theta_P)$, and a decoder $g_D(\cdot;\boldsymbol\theta_D)$; together, $\boldsymbol\theta=(\boldsymbol\theta_E,\boldsymbol\theta_P,\boldsymbol\theta_D)$ collects all learnable parameters of $f_{EP2D}(\cdot;\boldsymbol\theta)$. The encoder compresses an input CFR tensor into a compact latent representation $\mathbf{L}_t$; the predictor maps $\mathbf{L}_t$ to a latent representation $\mathbf{L}_{t+1}$ of the \emph{same} shape, one slot ahead; and the decoder maps a latent representation back to a CFR tensor. Because $\mathbf{L}_t$ and $\mathbf{L}_{t+1}$ live in the same latent space, the \emph{same} function $g_D(\cdot;\boldsymbol\theta_D)$, including the same parameters $\boldsymbol\theta_D$, can be applied to either: once to $\mathbf{L}_t$, yielding the refined estimate of the current slot, and once to $\mathbf{L}_{t+1}$, yielding the prediction for the next slot. This pair of weight-tied decoder branches realizes $f_{EP2D}(\cdot;\boldsymbol\theta)$ as a single multi-task backbone rather than two separately parameterized networks.

A single per-slot scalar bridges the real-scale estimates of Section~\ref{sec:systemModel} (\textit{i.e.}, $\hat{\mathbf{H}}_t^{(E)}$, $\hat{\mathbf{H}}_t^{(E')}$, and $\hat{\mathbf{H}}_{t+1}^{(P)}$) and the normalized, network-boundary tensors labeled in Fig.~\ref{fig:epd_overview} ($\hat{\mathbf{H}}_t^{(in)}$, $\hat{\mathbf{H}}_t^{(out,E)}$, and $\hat{\mathbf{H}}_{t+1}^{(out,P)}$): the mean magnitude of $\hat{\mathbf{H}}_t^{(E)}$ over subcarriers and OFDM symbols,
\begin{equation}
    a_t = \frac{1}{N_{SC}N_{sym}^{slot}}\sum_{k,n}\big|(\hat{\mathbf{H}}_t^{(E)})_{k,n}\big|.
    \label{eq:arch_norm}
\end{equation}
Writing $[\cdot,\cdot]$ for two real tensors stacked along a new channel dimension of size $2$, and $(\cdot)_{I}$, $(\cdot)_{Q}$ for the first and second channel slices of such a tensor (its in-phase and quadrature components), the network of~\eqref{eq:network} is then realized by the pipeline
\begin{equation}\label{eq:arch_in}
    \hat{\mathbf{H}}_t^{(in)} = \big[\Re\{\hat{\mathbf{H}}_t^{(E)}\},\,\Im\{\hat{\mathbf{H}}_t^{(E)}\}\big]/a_t, 
\end{equation}
\begin{equation}\label{eq:arch_latent}
    \begin{split}
        &\mathbf{L}_t = g_E\big(\hat{\mathbf{H}}_t^{(in)};\boldsymbol\theta_E\big), \\
        &\mathbf{L}_{t+1} = g_P(\mathbf{L}_t;\boldsymbol\theta_P), 
    \end{split}
\end{equation}
\begin{equation}\label{eq:arch_out}
    \begin{split}
        &\hat{\mathbf{H}}_t^{(out,E)} = g_D(\mathbf{L}_t;\boldsymbol\theta_D), \\
        &\hat{\mathbf{H}}_{t+1}^{(out,P)} = g_D(\mathbf{L}_{t+1};\boldsymbol\theta_D), 
    \end{split}
\end{equation}
\begin{equation}\label{eq:arch_denorm}
    \begin{split}
        &\hat{\mathbf{H}}_t^{(E')} = a_t\big[(\hat{\mathbf{H}}_t^{(out,E)})_{I} + j(\hat{\mathbf{H}}_t^{(out,E)})_{Q}\big], \\
        &\hat{\mathbf{H}}_{t+1}^{(P)} = a_t\big[(\hat{\mathbf{H}}_{t+1}^{(out,P)})_{I} + j(\hat{\mathbf{H}}_{t+1}^{(out,P)})_{Q}\big].
    \end{split}
\end{equation}

Normalizing by $a_t$ equalizes the dynamic range seen by the network across the operating signal-to-noise ratios without discarding the absolute channel gain, which~\eqref{eq:arch_denorm} restores exactly.

\subsection{Encoder}
\label{subsec:encoder}
The encoder (Fig.~\ref{fig:epd_overview}, left) implements $g_E(\cdot;\boldsymbol\theta_E)$, mapping the normalized, real/imaginary-stacked input tensor $\hat{\mathbf{H}}_t^{(in)}$ (size $N_{SC}\times N_{sym}^{slot}\times 2$) of~\eqref{eq:arch_in} to the latent $\mathbf{L}_t$ through two convolutional stages, both operating on the (subcarrier, OFDM-symbol) grid:
\begin{enumerate}
    \item An embedding stage consisting of a temporal convolution (T-Conv) with kernel size $1\times3$ (subcarrier $\times$ symbol) and $C_1=4$ channels, followed by batch normalization (BN) and a hyperbolic-tangent (tanh) activation. This stage mixes information across $3$ neighboring OFDM symbols while leaving the subcarrier and symbol resolution unchanged.
    \item A frequency convolution (F-Conv) with kernel size $N_{SC}^{PRB}\times1$ and $C_2=8$ channels, with stride $N_{SC}^{PRB}$ along the subcarrier axis. This non-overlapping, learned pooling compresses the $N_{SC}$ subcarriers into one $C_2$-dimensional embedding per PRB, with no activation applied to its output.
\end{enumerate}
The resulting latent is $\mathbf{L}_t\in\mathbb{R}^{N_{PRB}\times N_{sym}^{slot}\times C_2}$: the encoder reduces the frequency resolution from individual subcarriers to PRBs while expanding the channel depth, trading spectral resolution for a smaller representation that the predictor and decoder operate on. This design choice is essential to minimize the number of operations carried out at the prediction stage and, thus, maintain the overall computational complexity low.

\subsection{Predictor}
\label{subsec:predictor}
\begin{figure}[t]
    \centering
    \begin{subfigure}[t]{0.31\linewidth}
        \centering
        \includegraphics[width=\linewidth]{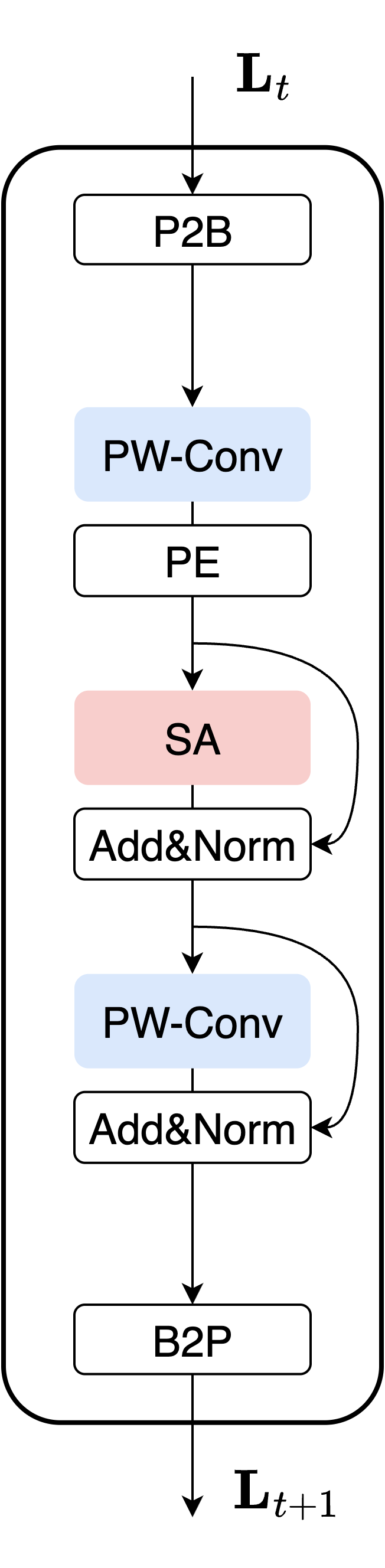}
        \caption{EP2D-SA}
        \label{fig:pred_mha}
    \end{subfigure}
    \hfill
    \begin{subfigure}[t]{0.31\linewidth}
        \centering
        \includegraphics[width=\linewidth]{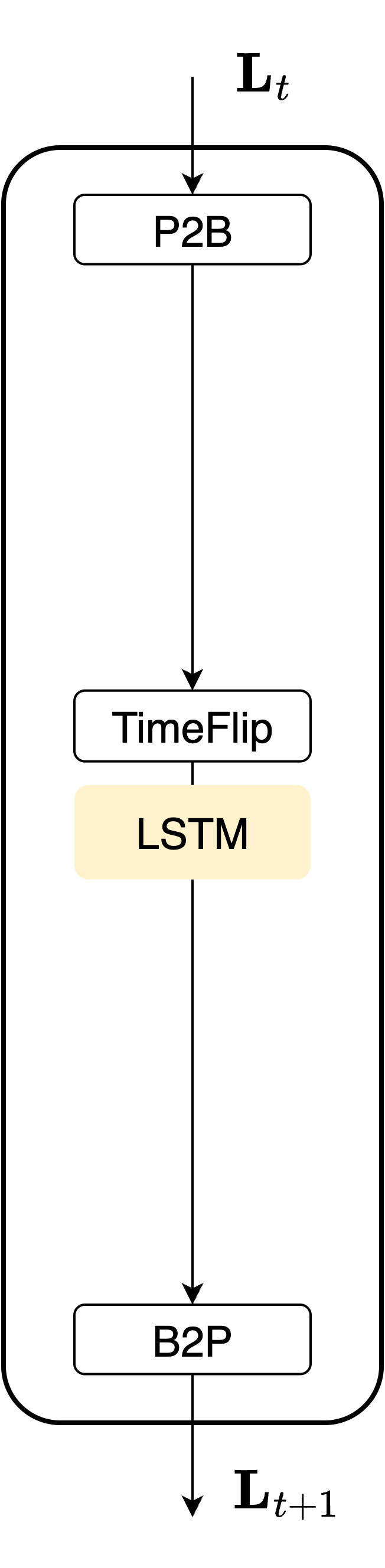}
        \caption{EP2D-LSTM}
        \label{fig:pred_lstm}
    \end{subfigure}
    \hfill
    \begin{subfigure}[t]{0.31\linewidth}
        \centering
        \includegraphics[width=\linewidth]{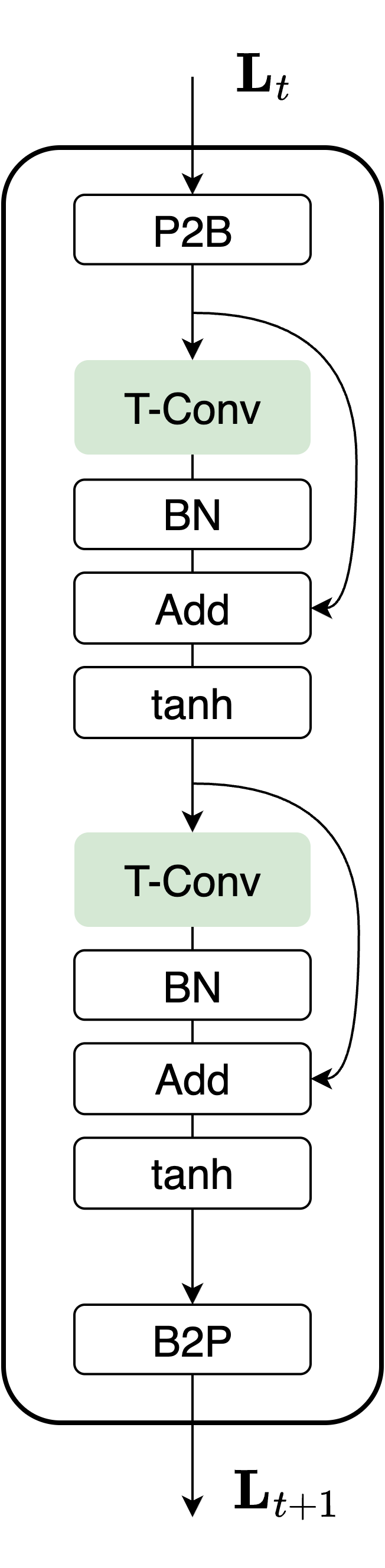}
        \caption{EP2D-TCN}
        \label{fig:pred_tcn}
    \end{subfigure}
    \caption{Diagram of the three considered EP2D predictor variants. }
    \label{fig:predictors}
\end{figure}

The predictor implements $g_P(\cdot;\boldsymbol\theta_P)$, mapping $\mathbf{L}_t$ to $\mathbf{L}_{t+1}\in\mathbb{R}^{N_{PRB}\times N_{sym}^{slot}\times C_2}$. We here propose three variants based on established prediction architectures, all acting along the OFDM-symbol axis (treating it as a length-$N_{sym}^{slot}$ sequence, independently per PRB). Their layer-level structure is shown in Fig.~\ref{fig:predictors}, where P2B and B2P denote the reshaping operations that move the PRB axis into and out of the batch dimension so that the symbol axis can be processed as a sequence.

\subsubsection{EP2D-SA}
The predictor input is first embedded by a point-wise convolution ($1\times1$ convolution, $C_2\to C_2$ channels), denoted as PW-Conv, to which a learned positional embedding (PE) over the $N_{sym}^{slot}$ symbol positions is added. The result is passed through a single standard Transformer encoder block, comprising:
\begin{itemize}
    \item a self-attention (SA) sub-layer with a single attention head and a query/key dimension $d_{SA}=4$, applied over the symbol axis, with its input added back to its output through a residual connection and followed by layer normalization (Add\&Norm);
    \item a position-wise feed-forward sub-layer, consisting of a PW-Conv expanding $C_2=8$ to $C_{FFN}=16$ channels, a tanh activation, and a PW-Conv contracting back to $C_2$ channels, concluding with a residual addition and layer normalization (Add\&Norm).
\end{itemize}
The EP2D-SA predictor is shown in Fig.~\ref{fig:predictors}(a).

\subsubsection{EP2D-LSTM}
The symbol axis of $\mathbf{L}_t$ is treated as a time sequence (independently per PRB) and processed by an LSTM layer with $C_2=8$ hidden units operating in sequence-to-sequence mode. As in~\cite{bib:JWCN_pred}, we reverse the sequence with a TimeFlip operation before feeding it to the LSTM layer: in this way, when the first output sample is generated without prior memory, it is based on the most recent sample rather than the most outdated one, thus improving the prediction accuracy without requiring the increased complexity of a bidirectional LSTM. The EP2D-LSTM predictor is shown in Fig.~\ref{fig:predictors}(b).

\subsubsection{EP2D-TCN}
This variant, shown in Fig.~\ref{fig:predictors}(c), employs two stacked residual T-Conv blocks operating along the symbol axis. Each block applies a $1\times5$ (subcarrier $\times$ symbol) dilated convolution to $C_2=8$ channels, followed by BN, a residual connection to the block's own input, and a tanh activation. The two blocks use dilation factors $1$ and $2$, respectively, to increase the receptive field of the predictor without employing larger (and more computationally expensive) kernels.

\subsection{Decoder}
\label{subsec:decoder}
The decoder (Fig.~\ref{fig:epd_overview}, right) implements $g_D(\cdot;\boldsymbol\theta_D)$, common to all three predictor variants and, as previously described, evaluated with the \emph{same} parameters $\boldsymbol\theta_D$ on both $\mathbf{L}_t$ and $\mathbf{L}_{t+1}$, producing the normalized tensors $\hat{\mathbf{H}}_t^{(out,E)}$ and $\hat{\mathbf{H}}_{t+1}^{(out,P)}$ of~\eqref{eq:arch_out}:
\begin{enumerate}
    \item a PW-Conv layer ($C_2\to C_2$ channels), followed by BN and tanh activation.
    \item a PW-Conv layer expanding the channel dimension to $C_1N_{SC}^{PRB}$ channels, followed by BN and tanh activation.
    \item Pixel shuffle: a depth-to-space reshaping with block size $N_{SC}^{PRB}\times1$, redistributing the $C_1N_{SC}^{PRB}$ channels into the subcarrier axis and expanding the $N_{PRB}$ PRB-level samples back to the full $N_{SC}$ subcarriers, while reducing the channel depth to $C_1=4$.
    \item an F-Conv layer with $3\times1$ (subcarrier $\times$ symbol) kernels mapping the $C_1=4$ channels to the $2$ output channels (real and imaginary parts), reconstructing the CFR estimate at full $N_{SC}\times N_{sym}^{slot}$ resolution.
\end{enumerate}
Steps 2-3 together implement a sub-pixel, or "pixel-shuffle", convolutional upsampling: rather than a transposed convolution, the channel dimension is first expanded by exactly the upsampling factor $N_{SC}^{PRB}$ (step 2), and the extra channels are then re-arranged into spatial (subcarrier) positions by the parameter-free depth-to-space reshape (step 3). This design choice generates subcarrier-level features from PRB-level ones, mirroring the resolution change performed by the encoder's strided F-Conv and avoiding the checkerboard artifacts that transposed convolutions are prone to.

\section{Training}
\label{sec:training}

This section details the main training techniques employed to learn the optimal values for $\boldsymbol\theta=(\boldsymbol\theta_E,\boldsymbol\theta_P,\boldsymbol\theta_D)$, including the loop unrolling and multi-step loss that make training match the inference recursion of Section~\ref{sec:systemModel}, the curriculum that makes optimizing this deep recursive graph tractable, and the remaining optimization details. All three considered predictor variants (EP2D-SA, EP2D-LSTM, EP2D-TCN) have been trained with the same parameters configuration; the only exception is the maximum learning rate (LR), which has been individually tuned through a LR range test. Table~\ref{tab:trainparams} summarizes the main training parameters shared by every model.

\begin{table}[t]
    \centering
    \caption{Main training parameters for the EP2D models.}
    \label{tab:trainparams}
    \renewcommand{\arraystretch}{1.1}
    \begin{tabular}{l l}
        \toprule
        \textbf{Parameter} & \textbf{Value} \\
        \midrule
        \multicolumn{2}{l}{\textit{Data generation}} \\
        Dataset type & On demand \\
        Training channel & NTN-TDL-C, $5$~km/h \\
        Training allocated PRBs & $N_{PRB}=4$ \\
        Data modulation & $16$-QAM \\
        Batch size & $2048$ \\
        Training $E_b/N_0$ range & $0$--$10$~dB \\
        \midrule
        \multicolumn{2}{l}{\textit{Optimizer and LR schedule}} \\
        Optimizer & Adam \\
        $\ell_2$ weight penalty & $10^{-6}$ \\
        LR warm-up & $40$ epochs, $\eta_{min}\!\to\!\eta_{max}$ \\
        LR schedule & Cosine annealing, $100$-epoch period \\
        LR decay per stage & $\times0.7$ \\
        Gradient-norm clipping & $1.0$ \\
        Early-stopping patience & $2$ cosine cycles \\
        Minimum LR & $\eta_{min}=10^{-4}$ \\
        \multirow{3}{*}{Maximum LR} & $\eta_{max}^{(\mathrm{EP2D\text{-}SA})}=6\cdot10^{-3}$ \\
         & $\eta_{max}^{(\mathrm{EP2D\text{-}LSTM})}=8\cdot10^{-3}$ \\
         & $\eta_{max}^{(\mathrm{EP2D\text{-}TCN})}=4\cdot10^{-3}$ \\
        \midrule
        \multicolumn{2}{l}{\textit{Loop unrolling and loss}} \\
        Unrolled slots & $N_{slot}^{LU}=4$ \\
        Curriculum budget per stage & $7$ cosine cycles \\
        \multirow{2}{*}{Loss weights} & $\lambda_e=0.3$ \\
         & $\lambda_p=0.7$ \\
        \bottomrule
    \end{tabular}
\end{table}

\subsection{Loop Unrolling and Training Loss}
\label{subsec:unroll}
Because the soft-EM operator of Section~\ref{sec:systemModel}-\ref{subsec:softem} is differentiable in $\hat{\mathbf{H}}_t^{(P)}$, the recursion of~\eqref{eq:network} can be unrolled over $N_{slot}^{LU}$ consecutive slots and trained as a single computational graph. Training reproduces the same recursion designed for inference, with the estimated CFR obtained as:
\begin{equation}\label{eq:unroll_recursion}
    \begin{cases}
        \hat{\mathbf{H}}_1^{(E)} = \mathrm{PA\text{-}DA}\Big(\big(\mathbf{X}_1\big)_{\mathcal{P}},\,\mathbf{Y}_1,\,N_0\Big), & t=1, \\
        \hat{\mathbf{H}}_t^{(E)} = \mathrm{softEM}\big(\hat{\mathbf{H}}_t^{(P)},\,\mathbf{Y}_t,\,N_0\big), & 2\leq t \leq N_{slot}^{LU},
    \end{cases}
\end{equation}
where $\mathrm{PA\text{-}DA}(\cdot)$ and $\mathrm{softEM}(\cdot)$ denote PA-DA channel estimation in the bootstrap phase and the composition of~\eqref{eq:softem_z}-\eqref{eq:softem_mstep} for the soft EM estimation, respectively. The same weight-tied $f_{EP2D}(\cdot;\boldsymbol\theta)$ is evaluated $N_{slot}^{LU}$ times, generating a refined and predicted CFR at each stage. Therefore, defining the normalized mean squared error (NMSE) between an output tensor $\hat{\mathbf{A}}$ and the corresponding ground truth $\mathbf{A}$ as
\begin{equation}\label{eq:NMSE}
    \mathrm{NMSE}(\hat{\mathbf{A}},\mathbf{A}) = \frac{1}{N_{sym}^{slot}N_{SC}}\sum_{k,n} \frac{\big|\hat{A}_{k,n}-A_{k,n}\big|^2}{\big|A_{k,n}\big|^2+\epsilon},
\end{equation}
we train the model using the following multi-step and multi-task loss function:
\begin{multline}
    \mathcal{L} = \frac{1}{W}\sum_{t=1}^{N_{slot}^{LU}} \Big[ w_e^{(t)}\,\mathrm{NMSE}\big(\hat{\mathbf{H}}_t^{(E')},\mathbf{H}_t\big) \\
    + w_p^{(t)}\,\mathrm{NMSE}\big(\hat{\mathbf{H}}_{t+1}^{(P)},\mathbf{H}_{t+1}\big) \Big],
    \label{eq:unroll_loss}
\end{multline}
with $w_e^{(t)}$ and $w_p^{(t)}$ being the $t$-th elements of carefully selected per-stage estimation and prediction weight vectors $\mathbf{w}_e$ and $\mathbf{w}_p$, respectively, such that $W=\sum_{t=1}^{N_{slot}^{LU}} (w_e^{(t)}+w_p^{(t)})$. By the chain rule, the gradient of the slot-$t$ term in~\eqref{eq:unroll_loss} reaches the weights of $f_{EP2D}(\cdot;\boldsymbol\theta)$ not only through its own evaluation, but through every earlier evaluation $1,\dots,t-1$ via the chain of soft-EM operators connecting them: the network is thus optimized to minimize error propagation over multiple stages. The per-slot weight vectors are obtained as $\mathbf{w}_e=\lambda_e\,\mathbf{u}$ and $\mathbf{w}_p=\lambda_p\,\mathbf{u}$, with $\lambda_e$ and $\lambda_p$ fixed throughout training and $\mathbf{u}$ being a unit-mean vector with elements $u^{(t)}=t/\big(\tfrac{1}{N_{slot}^{LU}}\sum_{j=1}^{N_{slot}^{LU}}j\big)$ that linearly up-weights later slots. This strategy aims at further counteracting error propagation by giving additional emphasis to slots further in time, where prediction errors have propagated the most.

\subsection{Curriculum Learning}
\label{subsec:curriculum}
Training the fully unrolled graph of~\eqref{eq:unroll_recursion} from scratch over all $N_{slot}^{LU}$ slots is unstable, since errors in early predictions compound across slots and the respective gradients may vanish due to the graph depth and the time-linear weight choice. We therefore grow the unroll depth gradually: training proceeds in $N_{slot}^{LU}$ stages, indexed by the number of active slots $n_{\mathrm{act}}\in\{1,\dots,N_{slot}^{LU}\}$, where only the leading $n_{\mathrm{act}}$ terms of~\eqref{eq:unroll_loss} (\textit{i.e.}, $t=1,\dots,n_{\mathrm{act}}$) contribute to the loss and gradient at any given stage. Similarly, $\mathbf{w}_e$ and $\mathbf{w}_p$ are recomputed at each stage based on $n_{\mathrm{act}}$. In an early stopping fashion, training advances to the next stage once the loss function at the current stage is determined to be converged: in particular, we evaluate the mean loss over each LR cosine cycle and consider the stage complete if the best per-cycle mean is not improved for $2$ consecutive cycles (up to a relative tolerance of $10^{-3})$. We observed that this per-cycle-mean criterion successfully equalized per-epoch loss noise, especially at deeper stages where loss variance is higher, avoiding prematurely advancing to the next stage. We also decay the maximum LR $\eta_{max}$ by a factor $0.7$ at each stage transition, further stabilizing optimization as the graph grows deeper.

\subsection{Optimization Setup}
\label{subsec:optim}
All models are trained with the Adam optimizer and an $\ell_2$ weight penalty of $10^{-6}$. The learning rate follows a linear warm-up over the first $40$ epochs, from $\eta_{min}$ to a peak value $\eta_{max}$, followed by cosine annealing with warm restarts every $100$ epochs. Global gradient-norm clipping further stabilizes backpropagation through the unrolled graph. Observations are non-uniformly distributed in terms of $E_b/N_0$, with higher emphasis placed to high $E_b/N_0$ samples with a quadratic weight distribution to improve performance under non-noise-limited conditions. During each training step, a synthetic batch of $2048$ samples is generated based on the system model of Section~\ref{sec:systemModel} and the parameters reported in Tables~\ref{tab:trainparams} and~\ref{tab:simparams} so that no two training steps reuse the same channel or noise realization. Through such strategy, validation becomes a \emph{nice to have} rather than a \emph{necessity}, as models cannot overfit to the dataset in the traditional sense. However, overfitting to the dataset \emph{statistics}, including fading model and Doppler spread, is still an issue, requiring dedicated assessments of the generalization capabilities of the models.

\section{Results}
\label{sec:results}
In this section, we report the results of a wide Monte Carlo simulation campaign carried out in MATLAB. Table~\ref{tab:simparams} summarizes the main simulation parameters considered in this work, including the selected numerology, modulation and coding schemes (MCSs), and channel configurations. We assume the number of slots scheduled for transmission $N_{slot}$ to be fixed; its real-time optimization in a link adaptation fashion is left for future works. In the following two Sections, we present the selected benchmark algorithms and evaluation metrics.

In line with~\cite{bib:defilippo2026drift}, we adopt the DM-RS configuration of the 3GPP NTN PUSCH performance requirements (\cite{bib:ts38.108}, Table 8.2.1.1-1). Pilots are inserted in a comb pattern at the OFDM symbol indices $\mathcal{I}_\pi=\{3,12\}$ (1-based indexing) over every other subcarrier, $\mathcal{S}_\pi=\{1,3,\dots,N_{SC}-1\}$, while the complementary subcarriers are left empty, $\mathcal{S}_\varnothing=\{2,4,\dots,N_{SC}\}$. Hence, $|\mathcal{P}|=|\mathcal{N}|=N_{SC}$, no data is carried by the pilot OFDM symbols, and $\beta_\pi=\sqrt{2}$. From the 5G NR perspective, this pilot configuration corresponds to mapping type A, single-symbol DM-RS with configuration type 1 and one additional DM-RS symbol, and 2 code division multiplexing (CDM) groups with a single port active. The additional DM-RS symbol is necessary to recover the phase drift within the slot caused by the residual CFO due to imperfect frequency synchronization. While the proposed framework applies to any pilot configuration that can be described through $\mathcal{I}_\pi$, $\mathcal{S}_\pi$, and $\mathcal{S}_\varnothing$, the EP2D models are trained for the configuration above. A different configuration would change the statistics of the bootstrap estimate; we leave the analysis on the robustness to different pilot configurations for future works.

\begin{table}[t]
    \centering
    \caption{Main simulation parameters.}
    \label{tab:simparams}
    \renewcommand{\arraystretch}{1.05}
    \small
    \begin{tabular}{@{}l p{4.3cm}@{}}
        \toprule
        \textbf{Parameter} & \textbf{Value} \\
        \midrule
        \multicolumn{2}{l}{\textit{Numerology}} \\
        NR numerology  & $\mu=0$ ($\Delta f=15$~kHz) \\
        Subcarriers per PRB & $N_{SC}^{PRB}=12$ \\
        Allocated PRBs & $N_{PRB}=8$ ($N_{SC}=96$) \\
        OFDM symbols per slot & $N_{sym}^{slot}=14$ \\
        Slot duration & $T_{slot}=1$~ms \\
        \midrule
        \multicolumn{2}{l}{\textit{Pilots}} \\
        NR DM-RS config. & Mapping type A, config.\ type 1, single-symbol, 1 add.\ symbol, 2 CDM groups, 1 port \\
        Pilot OFDM symbols & $\mathcal{I}_\pi=\{3,12\}$ \\
        Pilot subcarriers & $\mathcal{S}_\pi=\{1,3,\dots,N_{SC}-1\}$ \\
        Null subcarriers & $\mathcal{S}_\varnothing=\{2,4,\dots,N_{SC}\}$ \\
        \midrule
        \multicolumn{2}{l}{\textit{Modulation and coding}} \\
        \multirow{2}{*}{MCS index} & 9 ($M=4$, $R_c=679/1024$) \\
         &  16 ($M=16$, $R_c=658/1024$) \\
        LDPC max.\ decoder iterations & $10$ \\
        \midrule
        \multicolumn{2}{l}{\textit{NTN channel}} \\
        Fading profile & \{NTN-TDL-C, NTN-TDL-D\}~\cite{bib:tr38.811} \\
        UE speed & \{$5$, $30$\}~km/h \\
        Carrier frequency & $f_c=2$~GHz \\
        Delay spread & $30$~ns \\
        Satellite altitude & $600$~km (LEO) \\
        Elevation angle & $50^\circ$ \\
        Residual CFO & $3\sigma_f=0.1$~ppm $f_c$ ($\sigma_f\approx66.67$~Hz) \\
        Antenna configuration & $1\times1$ (SISO) \\
        \midrule
        \multicolumn{2}{l}{\textit{Link-level evaluation}} \\
        Slots per realization & $N_{slot}\in\{1,\dots,5\}$ \\
        MC trials per $E_b/N_0$ & up to $10^5$ \\
        \bottomrule
    \end{tabular}
\end{table}

\subsection{Benchmarks}
\label{subsec:benchmarks}
We compare the proposed EP2D models against two families of benchmarks. The first is a pair of classical predictors that observe the same per-slot data-aided estimate as EP2D. The second is our own DRIFT framework~\cite{bib:defilippo2026drift}, which, to the best of our knowledge, is the only other framework that addresses the same pilotless estimation-and-prediction loop in an NTN scenario.

\subsubsection{Classical Predictors}
\label{subsubsec:classical_bench}
Two classical per-subcarrier predictors are considered, both operating independently on each subcarrier's time series of data-aided estimates. We denote with $\hat{h}_n$ the time series' $n$-th sample, corresponding to OFDM-symbol index $n$ on a single subcarrier of interest.

\emph{Adaptive Wiener.} A length-$p$ linear MMSE predictor is re-fit at every slot from a sliding window of the $T_W$ most recent data-aided samples, where the window size is capped to $T_{W,max}=4N_{sym}^{slot}$. This is achieved by solving the Wiener-Hopf normal equations $\mathbf{R}\mathbf{a}=\mathbf{r}$, with $(\mathbf{R})_{j,i}=\hat\rho_{j-i}$ and $(\mathbf{r})_j=\hat\rho_{j+1}$, where $\hat{\rho}_m$ is the lag-$m$ sample autocorrelation $\hat\rho_{m}=\frac{1}{T_W-m}\sum_{n=m+1}^{T_W}\hat{h}_n \hat{h}_{n-m}^*$~\cite{bib:wienerPrediction}. We employ diagonal loading to regularize $\mathbf{R}$ against the near-singular Toeplitz structure occurring in short correlated windows. Multi-step prediction within the upcoming slot is obtained by iterating the resulting one-step predictor across the $N_{sym}^{slot}$ symbols horizon, feeding each prediction back as if observed. To avoid overfitting to noisy samples when the window is small, we scale $p$ based on the sliding window size $T_W$, setting its value to $1$ for the first slot prediction and ramping it to $4$ when the maximum window size $T_{W,max}$ is reached.

\emph{Extended Kalman filter (EKF).} Each subcarrier is modeled as a complex AR(2) process rotated by the residual CFO, having state
\begin{equation}
    \mathbf{s}_n=\big[\Re\{h_n\},\,\Im\{h_n\},\,\Re\{h_{n-1}\},\,\Im\{h_{n-1}\},\,\omega_n\big]^\top,
\end{equation}
with state-transition and observation models
\begin{equation}\label{eq:ekf_model}
    \begin{split}
        h_n &= e^{j\omega_{n-1}}a_1 h_{n-1} + e^{j2\omega_{n-1}}a_2 h_{n-2} + v_n, \\
        \omega_n &=\omega_{n-1}+\nu_{n},\\
        \hat{h}_n &= h_n + e_n,
    \end{split}
\end{equation}
where $\omega_n$ is a slowly time-varying residual CFO modeled as a random walk, and $v_n\sim\mathcal{CN}(0,q_h)$, $\nu_n\sim\mathcal{N}(0,q_\omega)$, and $e_n\sim\mathcal{CN}(0,N_0)$ are mutually independent white processes modeling the AR(2) innovation (variance $q_h$), the CFO drift (variance $q_\omega=10^{-5}$~rad$^2$), and the observation noise (complex variance $N_0$), respectively. As the per-step rotation depends nonlinearly on the state itself, the model is tracked with an EKF. The real AR(2) coefficients $a_1,a_2$, the innovation variance $q_h$, and the initial CFO $\omega_1$ are identified once per realization from a closed-form Yule-Walker fit on the first slot's de-rotated observations. This benchmark instantiates the classical AR/Kalman family of~\cite{kim2021kalmanml} adapted to the dynamics of the NTN channel.

\subsubsection{DRIFT Baselines}
\label{subsubsec:drift_bench}
DRIFT~\cite{bib:defilippo2026drift} takes a sequential approach to the refinement-prediction problem, introducing a single channel-refinement stage that feeds a dedicated prediction model. Because of the non-differentiable PA-DA channel estimation step, DRIFT is trained on a single slot refinement/prediction and run in an open-loop at inference, thus propagating errors as the prediction carries forward. We include both predictor variants evaluated in~\cite{bib:defilippo2026drift} as baselines, \textit{i.e.}, a hybrid CNN-LSTM~\cite{bib:JWCN_pred} and a TCN~\cite{bib:commStd_NOMApred}. Both prediction models share the same encoder-predictor-decoder design philosophy as the proposed EP2D architecture to reduce the computational complexity, employing a single decoder as their MACs budget is dedicated entirely to prediction rather than both prediction and estimation. Furthermore, their inference is architecturally limited to input CFRs spanning 4 PRBs: for this reason, we have selected $N_{PRB}=8$ such that refinement/prediction can be carried out by splitting the input CFR subcarrier-wise in two.

\subsection{Evaluation Metrics}
\label{subsec:metrics}
While the NMSE formulation used in~\eqref{eq:NMSE} assesses estimation/prediction accuracy, it does not provide information on the impact on link-level metrics. The BLER is the rate at which transmitted LDPC codewords, each carried by a slot, fail to decode correctly. We note that hybrid automatic repeat request (HARQ) is not considered here. Denoting $m=\log_2 M$ the number of bits per data symbol and $R_c$ the LDPC code rate, the effective throughput delivered by slot $t$ is:
\begin{equation}\label{eq:rate_k}
    \Psi_t = \frac{m R_c N_{RE}^{(t)}}{T_{slot}}\big(1-\mathrm{BLER}_t\big)\,,
\end{equation}
where $T_{slot}$ is the slot duration and $N_{RE}^{(t)}$ is the number of resource elements in slot $t$ that carry data symbols, reflecting the overhead reduction following the DM-RS removal:
\begin{equation}\label{eqn:reData}
    N_{RE}^{(t)}=\begin{cases}
        N_{SC}N_{sym}^{slot}-\lvert\mathcal{P}\rvert-\lvert\mathcal{N}\rvert, & t=1, \\
        N_{SC}N_{sym}^{slot}, & 2\leq t \leq N_{slot}.
    \end{cases}
\end{equation}
The spectral efficiency (SE) achieved by running the receiver open-loop for $N_{slot}$ consecutive slots is the corresponding cumulative average, normalized by the occupied bandwidth $N_{SC}\Delta f$:
\begin{equation}\label{eq:se}
    \Gamma(N_{slot}) = \frac{1}{N_{SC}\Delta f\,N_{slot}}\sum_{t=1}^{N_{slot}} \Psi_t \quad \text{[bit/s/Hz]}.
\end{equation}
Finally, the SE gain reports the relative improvement, in percent, of running for $N_{slot}$ slots over a classical estimation-based OFDM system,
\begin{equation}
    \Gamma_\%(N_{slot}) = \Big(\frac{\Gamma(N_{slot})}{\Gamma^{(E)}}-1\Big)\cdot 100,
    \label{eq:se_gain}
\end{equation}
where $\Gamma^{(E)}$ represents the SE achieved with PA channel estimation in the classical OFDM system. Unless otherwise stated, $\Gamma^{(E)}$ is computed with the same pilot configuration as the bootstrap slot, \textit{i.e.}, with $\lvert\mathcal{I}_\pi\rvert=2$. We note that more accurate pilot-based estimators (\textit{e.g.}, LMMSE) or Rel-17 DM-RS bundling for joint channel estimation across slots~\cite{bib:tr38.830} improve the accuracy of the channel estimate underlying $\Gamma^{(E)}$, but not its DM-RS overhead, which is the focus of this work. Their impact on $\Gamma^{(E)}$ is limited to the term $(1-\mathrm{BLER})$ in~\eqref{eq:rate_k}, which is close to $1$ in the $E_b/N_0$ regime where pilotless operation is beneficial (Section~\ref{subsec:se_ebn0}); below that regime, a scheduler would retain DM-RS in every slot. Furthermore, both techniques are complementary to the proposed approach, as they would equally improve the bootstrap estimate at $t=1$. Notably, as reported in~\cite{bib:defilippo2026drift}, increasing $N_{slot}$ leads to diminishing returns. Indeed, in the error-free regime characterized by $\mathrm{BLER}_t \to 0$ we have
\begin{equation}
    \Gamma_\%^{(EF)}(N_{slot}) = \Big(\frac{N_{slot}N_{SC}N_{sym}^{slot}-\lvert\mathcal{P}\rvert-\lvert\mathcal{N}\rvert}{N_{slot}\left(N_{SC}N_{sym}^{slot}-\lvert\mathcal{P}\rvert-\lvert\mathcal{N}\rvert\right)}-1\Big)\cdot 100.
    \label{eq:se_gain_ef}
\end{equation}
Based on \eqref{eq:se_gain_ef}, it can be observed that, for the pilot configuration considered in this work, most of the SE gain can be achieved scheduling sequences of one regular slot and 4 pilotless slots, \textit{i.e.}, $\Gamma_\%^{(EF)}(5)\approx 13.33\%$ while $\Gamma_\%^{(EF)}(N_{slot}\to\infty)\approx 16.67\%$.

\subsection{Normalized Mean Squared Error}
\label{subsec:nmse}
\begin{table}[t]
    \centering
    \caption{NMSE loss over the test dataset for the considered EP2D variants. The value in bold represents the lowest achieved test NMSE.}
    \label{tab:loss}
    \begin{tabular}{lccc}
        \toprule
                    & EP2D-SA                       & EP2D-LSTM             & EP2D-TCN \\
        \midrule
        Test loss   & $\mathbf{2.15\cdot 10^{-2}}$ & $5.11\cdot 10^{-2}$  & $5.69\cdot 10^{-2}$ \\
        \bottomrule
    \end{tabular}
\end{table}
\begin{figure}[t]
    \centering
    \includegraphics[width=0.85\linewidth]{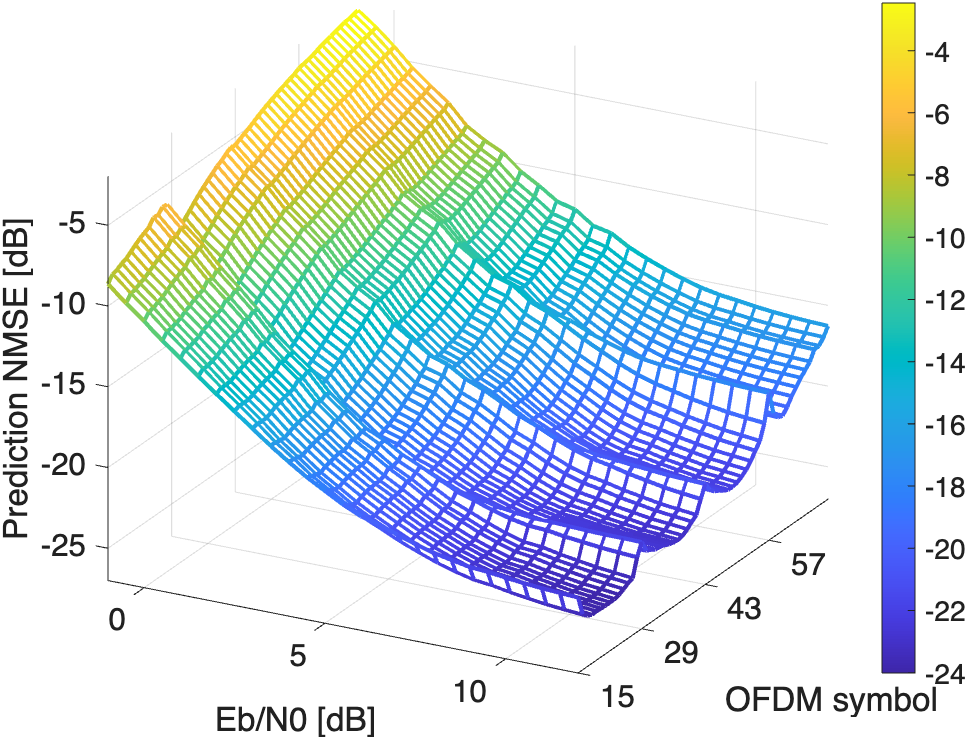}
    \caption{Prediction NMSE of EP2D-SA versus OFDM symbol index (slots $2$-$5$) and $E_b/N_0$ under training conditions. OFDM symbol axis ticks indicate the first OFDM symbol of each slot.}
    \label{fig:nmse_mesh}
\end{figure}
We evaluate the multi-step training loss~\eqref{eq:unroll_loss} on a held-out test set composed of 20k CFRs generated under the same conditions as training (NTN-TDL-C fading, $5$~km/h UE speed, $16$-QAM data symbols). We report the achieved test loss for the three EP2D variants in Table~\ref{tab:loss}. The results show that EP2D-SA achieves a test loss more than 2$\times$ smaller than either of the two remaining models. Due to the identical training configuration and an encoder/decoder structure, the gap can be attributed to the self-attention predictor itself: this confirms that the observations drawn by recent literature on transformer-based predictions in TNs, which employ significantly more complex models than EP2D-SA to cope with the richer multipath and longer delay spread (\textit{e.g.},~\cite{bib:transformerPilotToPred,bib:transformerPilotToPredMIMO}), are also valid for low-complexity Transformers in NTNs. In Fig.~\ref{fig:nmse_mesh}, we isolate the unweighted prediction NMSE achieved with the EP2D-SA model over both $E_b/N_0$ and the OFDM symbol index of the four predicted slots, thus only averaging on $10^5$ Monte Carlo iterations and $N_{SC}$ subcarriers. As expected, NMSE improves monotonically with $E_b/N_0$ at every symbol, by over $10$~dB between the lowest and highest $E_b/N_0$ values swept. Intuitively, the NMSE is lowest immediately after each soft-EM refinement and degrades toward the end of the slot, then partially resets at the next slot boundary once a fresh data-aided observation becomes available. However, prediction at $E_b/N_0<5$~dB is not accurate enough to achieve such reset, and the slot boundary is highlighted by an increase in NMSE rather than an improvement.

\subsection{Robustness to PRB Allocation Mismatch}
\label{subsec:PRBScaling}
As previously reported, the EP2D architecture is designed such that it can operate regardless of the number of scheduled PRBs; however, the models are trained considering a fixed user bandwidth allocation, potentially biasing the model with respect to different allocations. We here analyze whether the estimation and prediction accuracy degrades when different PRB allocations are employed. Based on Table \ref{tab:loss}, we select EP2D-SA for this evaluation. In particular, the model trained with $N_{PRB}=4$ (Table~\ref{tab:trainparams}) is tested without any retraining or fine-tuning over $N_{PRB}\in\{4,8,10,16,22\}$, \textit{i.e.}, over allocations up to $5.5\times$ the training bandwidth, under the training channel conditions (NTN-TDL-C, $5$~km/h), with QPSK data symbols and $E_b/N_0=8$~dB.
\begin{figure}[t]
    \centering
    \begin{subfigure}[t]{0.49\linewidth}
        \centering
        \includegraphics[width=\linewidth]{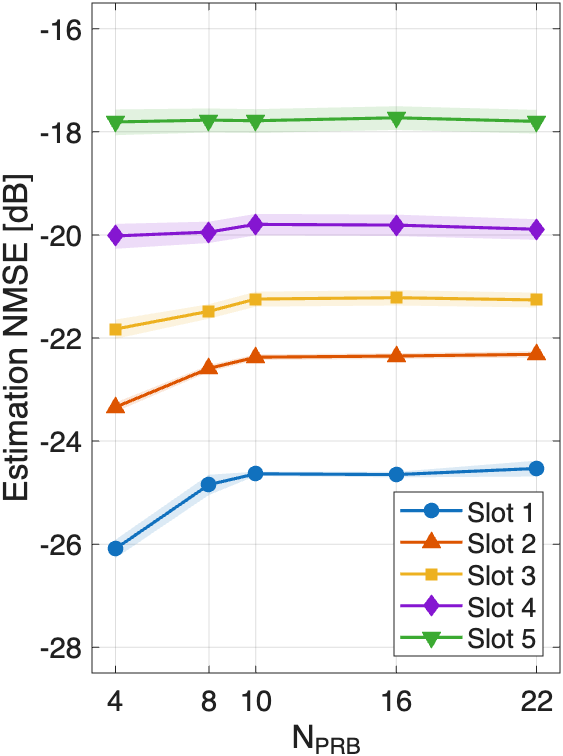}
        \caption{Estimation NMSE}
        \label{fig:prb_nmse_est}
    \end{subfigure}
    \begin{subfigure}[t]{0.49\linewidth}
        \centering
        \includegraphics[width=\linewidth]{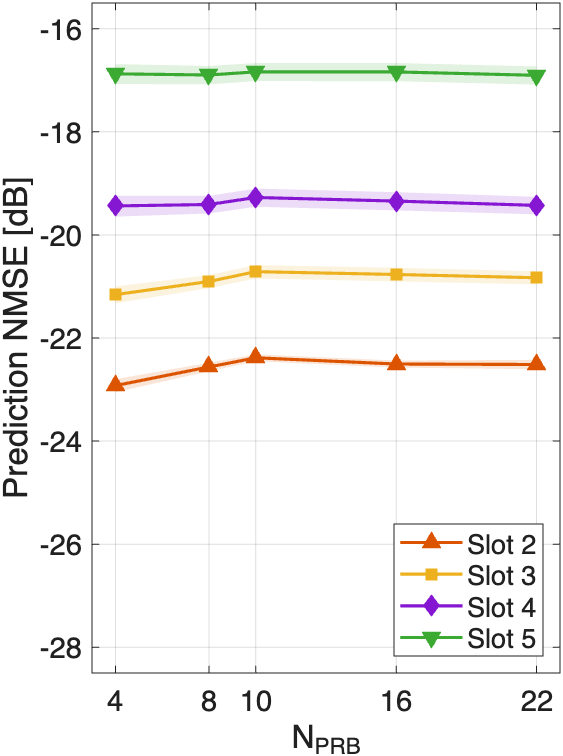}
        \caption{Prediction NMSE}
        \label{fig:prb_nmse_pred}
    \end{subfigure}
    \caption{Estimation and prediction NMSE versus $N_{PRB}$ at different slot indices (QPSK, $E_b/N_0=8$ dB, NTN-TDL-C, $5$~km/h).}
    \label{fig:prb_nmse}
\end{figure}
Each curve in Fig.~\ref{fig:prb_nmse} includes a $95\%$ confidence interval (shaded area), obtained as follows. Let $\nu_t^{(i)}$ denote the NMSE~\eqref{eq:NMSE} between the estimated (or predicted) CFR and the true CFR of slot $t$ in the $i$-th Monte Carlo trial, \textit{i.e.}, averaged over the $N_{SC}$ subcarriers and $N_{sym}^{slot}$ OFDM symbols of the slot. The NMSE reported in Fig.~\ref{fig:prb_nmse} is the sample mean $\bar\nu_t=\frac{1}{N_{MC}}\sum_{i=1}^{N_{MC}}\nu_t^{(i)}$ over $N_{MC}=10^5$ trials, each drawing independent data bits, noise, and channel realizations. As the trials are independent and identically distributed, by the central limit theorem $\bar\nu_t$ is approximately Gaussian with standard error $\sigma_t/\sqrt{N_{MC}}$, where $\sigma_t^2$ is the variance of the per-trial NMSE $\nu_t^{(i)}$. The confidence interval can thus be obtained as
\begin{equation}\label{eq:nmse_ci}
    \mathrm{CI}_t = \Big[\bar\nu_t - z\,\frac{\hat\sigma_t}{\sqrt{N_{MC}}},\;\bar\nu_t + z\,\frac{\hat\sigma_t}{\sqrt{N_{MC}}}\Big],
\end{equation}
where $\hat\sigma_t$ is the unbiased sample estimate of $\sigma_t$ and $z=\Phi^{-1}(0.975)\approx1.96$, with $\Phi(\cdot)$ being the standard normal cumulative distribution function. Since the dB scale is a nonlinear function of the mean, the interval is computed in the linear domain and then converted to dB, resulting in asymmetric bands that are wider below the curve than above it.

Fig.~\ref{fig:prb_nmse_est} and Fig.~\ref{fig:prb_nmse_pred} report the estimation and prediction NMSE, respectively, as a function of $N_{PRB}$ over $N_{slot}=5$ scheduled slots (notably, the curve at slot index $t=1$ is reported for estimation only). The plots reveal that the estimation NMSE on the first slot (the only one containing DM-RS) degrades from $\approx-26.1$~dB to $\approx-24.8$~dB when doubling $N_{PRB}$ from $4$ to $8$. This gap can be attributed to the mean magnitude normalization parameter $a_t$, computed through ~\eqref{eq:arch_norm} in the EP2D preprocessing step, resulting in wider data dynamics for larger bandwidth allocations: indeed, no degradation happens for $N_{PRB}\geq10$. As the prediction horizon grows, such effect becomes less pronounced as the estimation accuracy becomes more and more error-propagation-limited, until the NMSE becomes practically independent of $N_{PRB}$ from the fourth slot onwards. Similar observations can be drawn for the prediction NMSE.

To assess whether two allocations are statistically distinguishable, we further compute the NMSE difference of each allocation $N_{PRB}=a$ with respect to the training one, $N_{PRB}=4$, \textit{i.e.}, $\Delta_t^{(a)}=10\log_{10}\big(\bar\nu_t^{(a)}/\bar\nu_t^{(4)}\big)$ in dB. Being the two runs independent, the relative variances of the two means add, and the half-width of the $95\%$ confidence interval of $\Delta_t^{(a)}$ follows from the delta method~\cite{bib:casellaBerger} as
\begin{equation}\label{eq:nmse_diff_ci}
    \delta_t^{(a)} = \frac{10\,z}{\ln 10}\sqrt{\bigg(\frac{\hat\sigma_t^{(a)}}{\sqrt{N_{MC}}\,\bar\nu_t^{(a)}}\bigg)^2+\bigg(\frac{\hat\sigma_t^{(4)}}{\sqrt{N_{MC}}\,\bar\nu_t^{(4)}}\bigg)^2}.
\end{equation}
An interval $\Delta_t^{(a)}\pm\delta_t^{(a)}$ containing zero indicates that the two allocations cannot be distinguished at the $95\%$ confidence level. For the estimation NMSE, the allocations with $N_{PRB}\geq8$ are $0.34$-$0.61$~dB worse than $N_{PRB}=4$ at slot index 3, with $\delta_3^{(a)}\leq0.24$~dB, and are therefore statistically distinguishable; at subsequent slot indices, all intervals contain zero ($|\Delta_4^{(a)}|\leq0.23$~dB with $\delta_4^{(a)}\approx0.32$~dB at slot $t=4$, $|\Delta_5^{(a)}|\leq0.08$~dB with $\delta_5^{(a)}\approx0.34$~dB at slot $t=5$). For the prediction NMSE, the same conclusions hold, with slot-4 and slot-5 NMSE being statistically indistinguishable for different PRB allocations.

Such behavior is consistent with the PRB-local structure of the EP2D architecture. Indeed, the only interactions across PRBs are the scalar normalization $a_t$ of~\eqref{eq:arch_norm} and the $3\times1$ F-Conv layer at the decoder output, which mixes adjacent subcarriers at PRB boundaries. As a consequence, increasing $N_{PRB}$ essentially replicates the same per-PRB processing learned during training, rather than presenting the model with an input of a different nature. The only mismatch results from a local normalization when the allocated bandwidth is small enough, which matters the most for the pilot-based slot only and fades over the following slots.

\subsection{Link-Level Performance on the Training Channel}
\label{subsec:c5_results}
\begin{figure}[t]
    \centering
    \begin{subfigure}[t]{\linewidth}
        \centering
        \includegraphics[width=\linewidth]{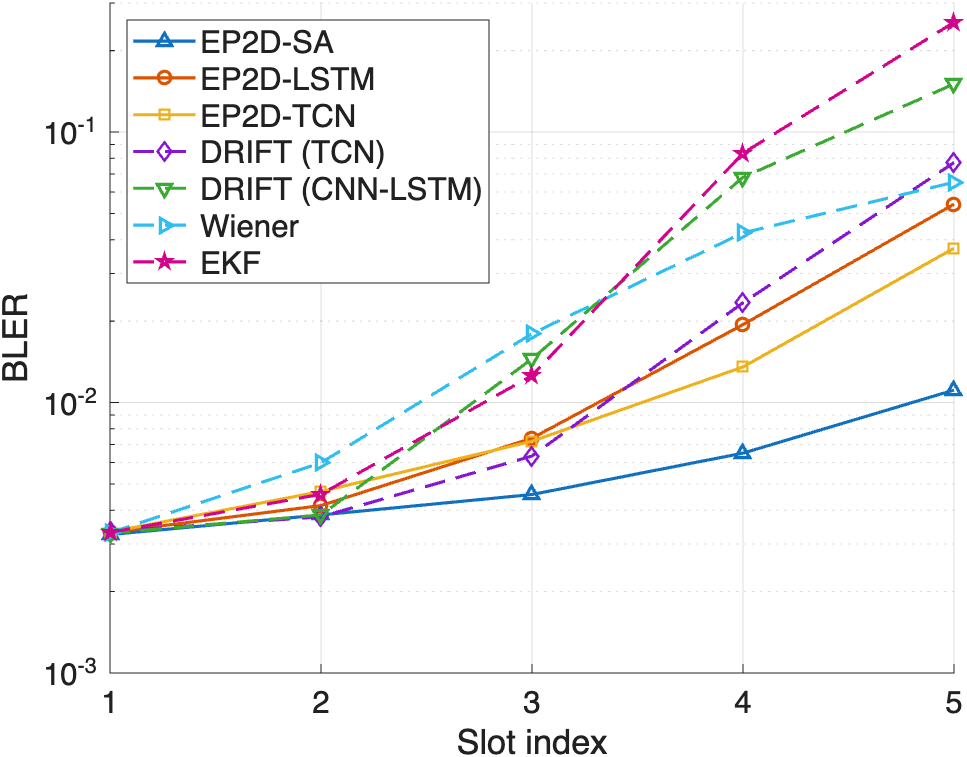}
        \caption{BLER}
        \label{fig:c5_bler}
    \end{subfigure}
    \\
    \begin{subfigure}[t]{\linewidth}
        \centering
        \includegraphics[width=\linewidth]{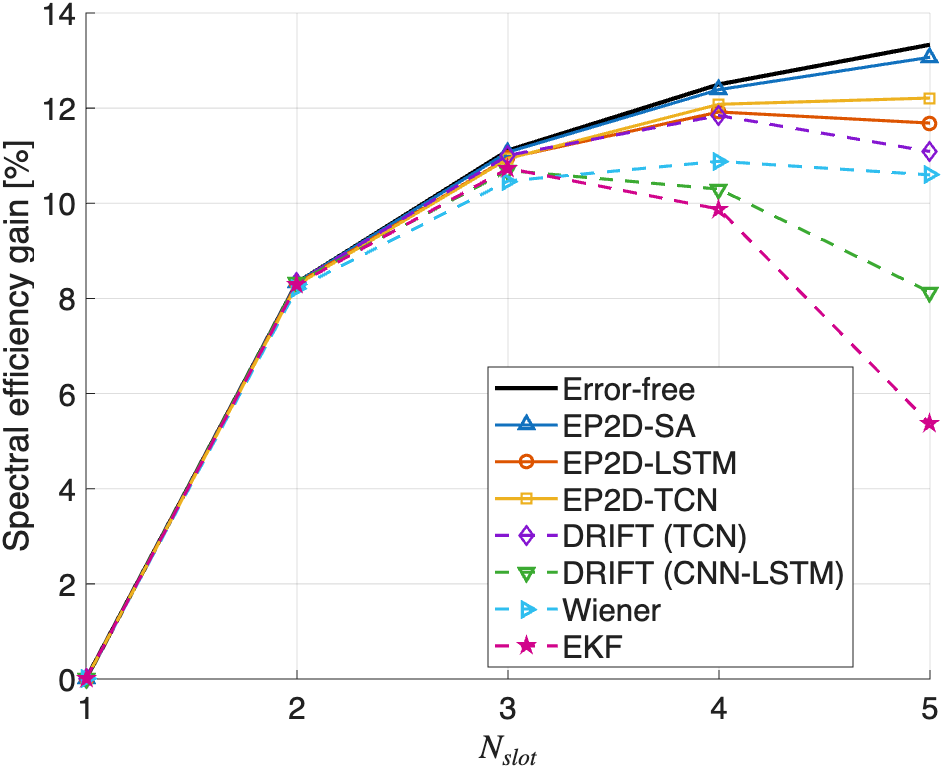}
        \caption{SE gain}
        \label{fig:c5_segain}
    \end{subfigure}
    \caption{Link-level performance under matching training/test channel conditions (NTN-TDL-C, $5$~km/h, QPSK, $E_b/N_0=8$~dB).}
    \label{fig:c5_results}
\end{figure}
Fig.~\ref{fig:c5_results} compares all three EP2D variants against the selected benchmarks at $E_b/N_0=8$~dB on the same channel configuration considered during training, \textit{i.e.}, NTN-TDL-C with $5$~km/h of UE speed, setting the MCS index to 9. Therefore, we intentionally introduce a modulation order mismatch between training and test, transmitting QPSK data symbols in this evaluation. We report the achieved BLER as a function of the slot index in Fig.~\ref{fig:c5_bler}. The plot shows that EP2D-SA maintains the lowest BLER as the slot index increases: at the last slot considered (index 5), the achieved BLER is just over $10^{-2}$: a $5$-$22\times$ gain over classical benchmarks ($\approx 6.5 \cdot 10^{-2}$ for Wiener, over $2.5\cdot 10^{-1}$ for EKF) and a significant improvement with respect to other learning-based models, consistent with the test loss analysis of the previous Section and with the soft-EM design choice against DRIFT's hard-decision refinement. Fig.~\ref{fig:c5_segain} shows the impact of the BLER on the SE gain, weighting the increased error rates at high slot indices together with the lower DM-RS overhead. Notably, we remark that, while the BLER is evaluated on each individual slot, the SE gain aggregates the BLER-weighted SE over the first $N_{slot}$ slots. We report with a black line the error-free curve based on \eqref{eq:se_gain_ef}, representing the theoretical SE gain for a zero-BLER link. Every model closely tracks the error-free curve up until $N_{slot}=3$ (within a fraction of a percentage point of the $\Gamma_\%^{(EF)}(3)\approx11.1\%$ bound). Beyond that point, only the EP2D variants, the TCN-based DRIFT model, and the Wiener predictor provide additional gains: EP2D-SA and EP2D-TCN achieve a peak SE gain of $\Gamma_\%(5)=13.1\%$ and $\Gamma_\%(5)=12.2\%$, respectively, at the largest $N_{slot}$ value considered; Wiener, EP2D-LSTM, and DRIFT-TCN reach their maximum SE gain at $N_{slot}=4$. Conversely, the EKF and DRIFT-LSTM curves fall back after $N_{slot}=3$ as their rapidly growing BLER erodes the gain in data resource elements.

\subsection{Spectral Efficiency versus $E_b/N_0$}
\label{subsec:se_ebn0}
\begin{figure}[t]
    \centering
    \begin{subfigure}[t]{\linewidth}
        \centering
        \includegraphics[width=\linewidth]{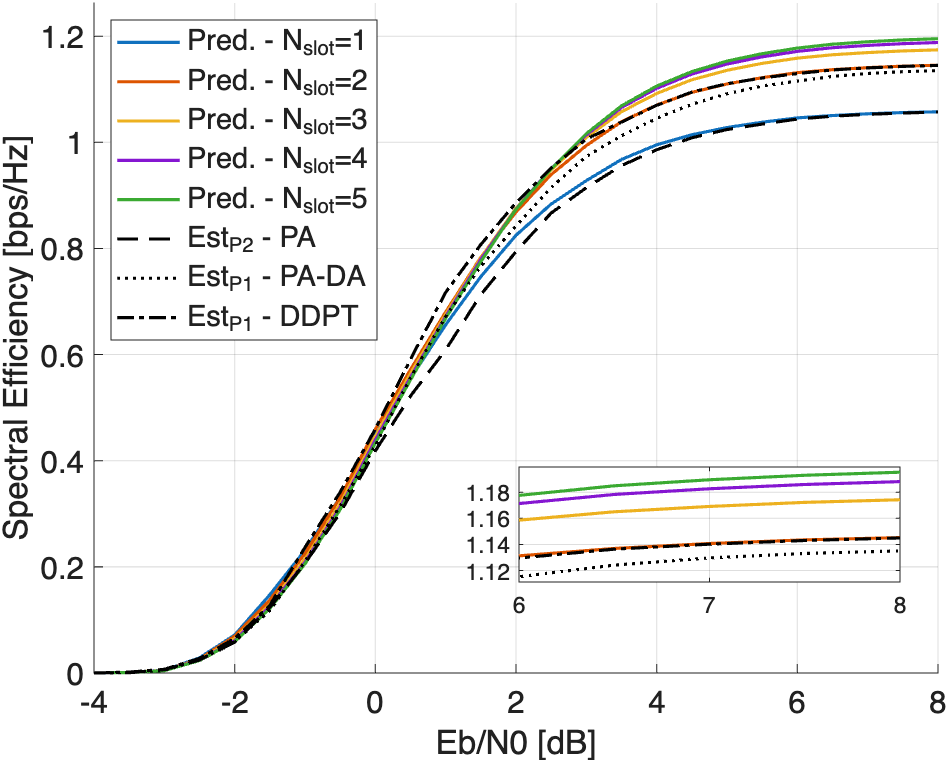}
        \caption{QPSK}
        \label{fig:se_qpsk}
    \end{subfigure}
    \\
    \begin{subfigure}[t]{\linewidth}
        \centering
        \includegraphics[width=\linewidth]{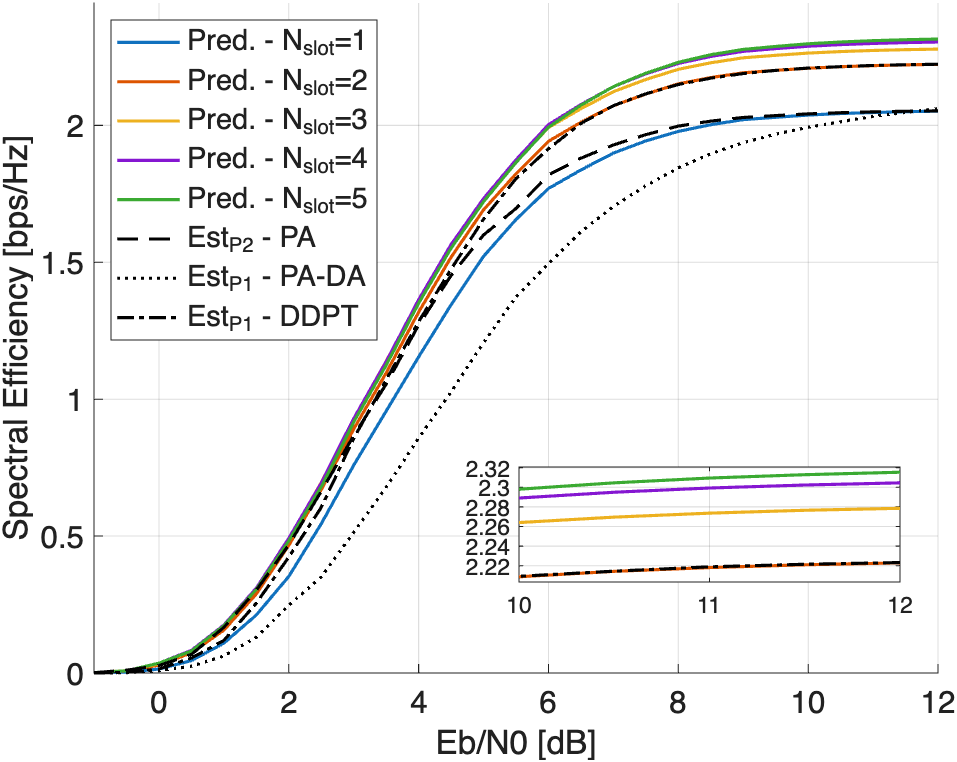}
        \caption{16-QAM}
        \label{fig:se_16qam}
    \end{subfigure}
    \caption{SE with EP2D-SA and estimation-based baselines versus $E_b/N_0$ for $N_{slot}=1,\dots,5$ (NTN-TDL-C, $5$~km/h).}
    \label{fig:se_ebn0}
\end{figure}

\begin{figure*}[t]  % Moved here to push them up close to the corresponding paragraph
    \centering
    \begin{subfigure}[t]{0.31\linewidth}
        \centering
        \includegraphics[width=\linewidth]{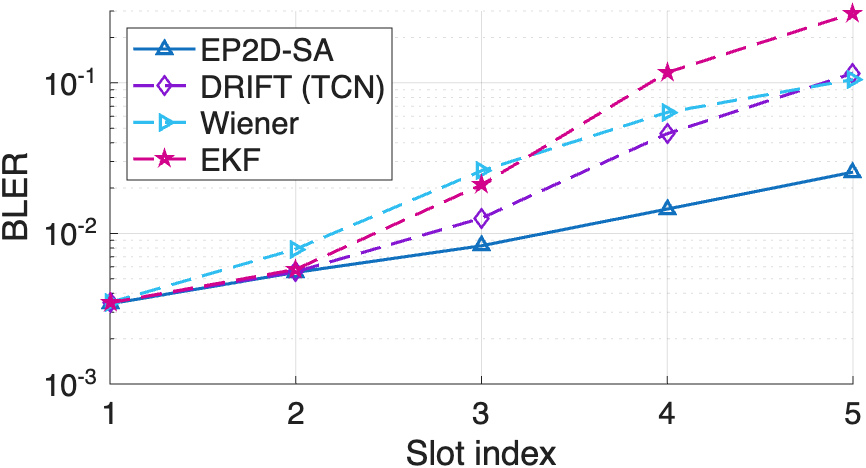}
        \caption{BLER, C30}
        \label{fig:rob_bler_c30}
    \end{subfigure}
    \hfill
    \begin{subfigure}[t]{0.31\linewidth}
        \centering
        \includegraphics[width=\linewidth]{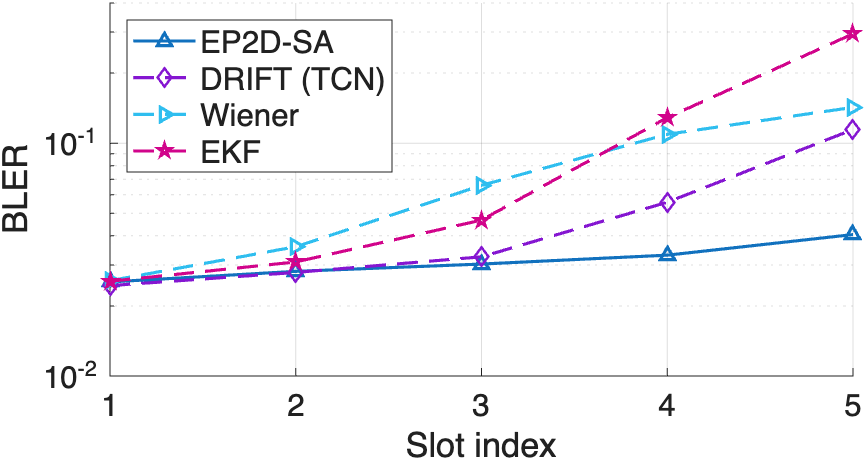}
        \caption{BLER, D5}
        \label{fig:rob_bler_d5}
    \end{subfigure}
    \hfill
    \begin{subfigure}[t]{0.31\linewidth}
        \centering
        \includegraphics[width=\linewidth]{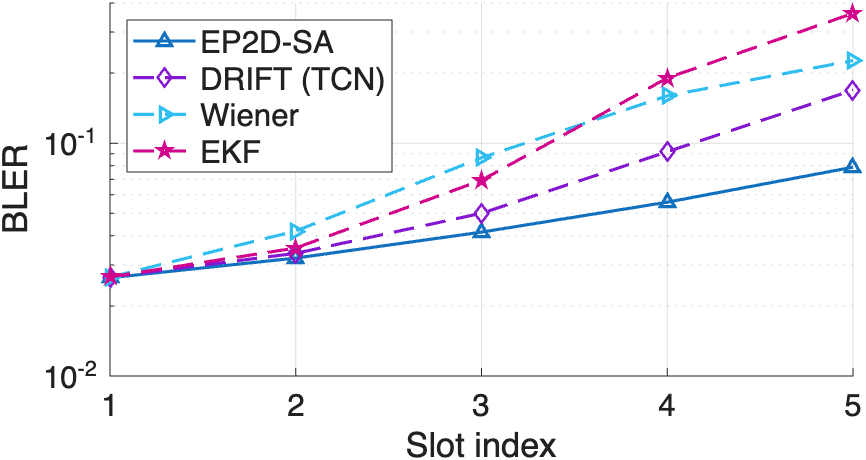}
        \caption{BLER, D30}
        \label{fig:rob_bler_d30}
    \end{subfigure}
    \\[4pt]
    \begin{subfigure}[t]{0.31\linewidth}
        \centering
        \includegraphics[width=\linewidth]{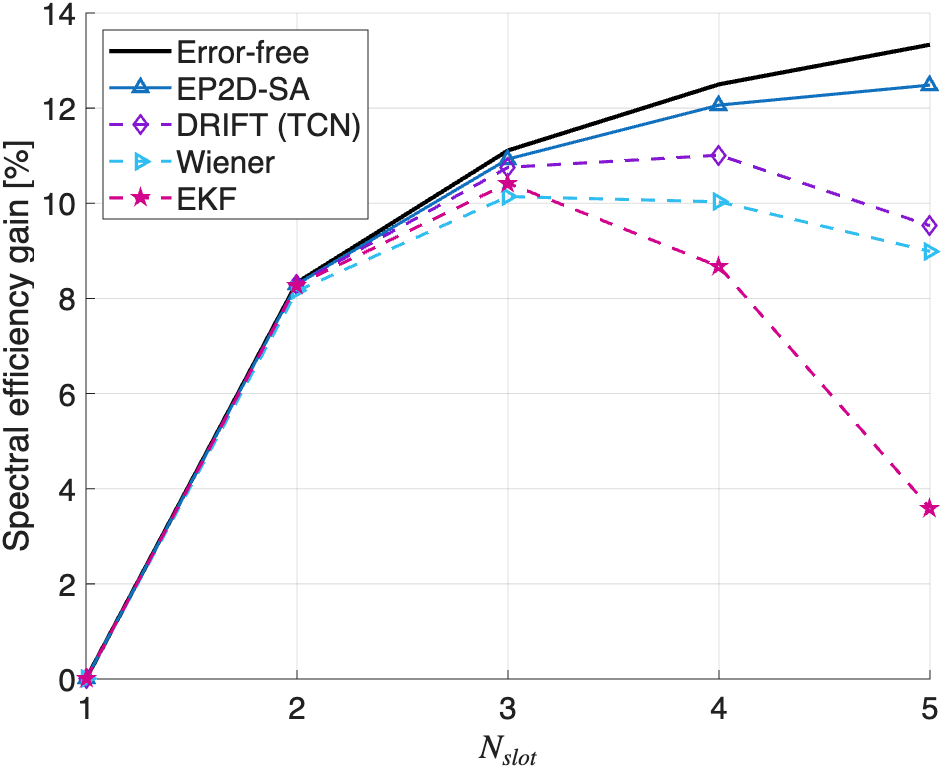}
        \caption{SE gain, C30}
        \label{fig:rob_se_c30}
    \end{subfigure}
    \hfill
    \begin{subfigure}[t]{0.31\linewidth}
        \centering
        \includegraphics[width=\linewidth]{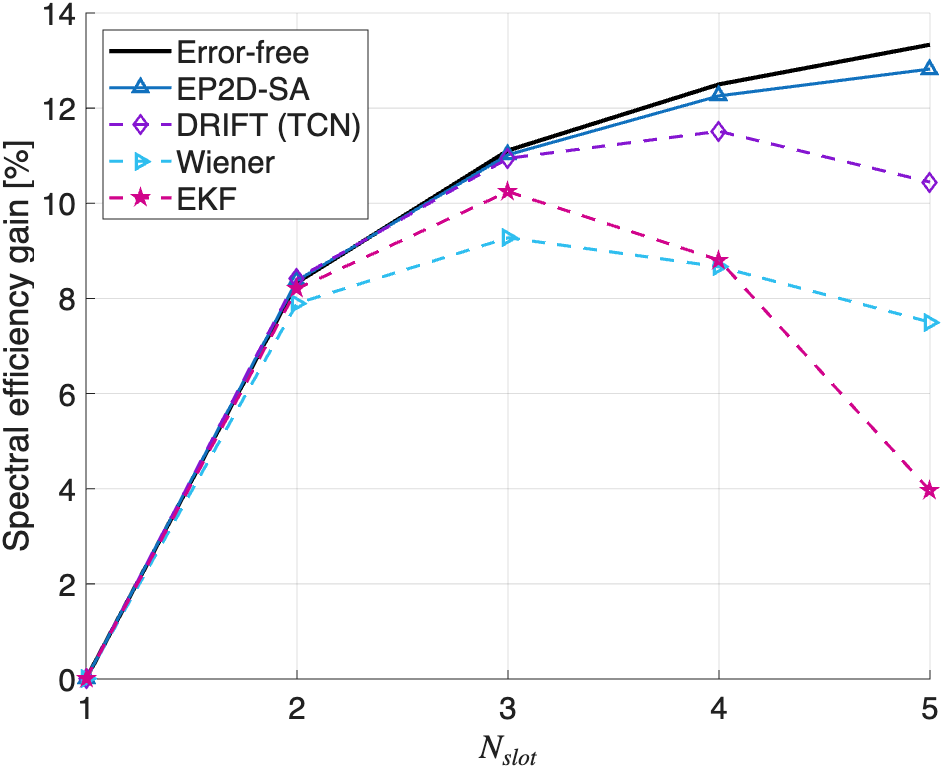}
        \caption{SE gain, D5}
        \label{fig:rob_se_d5}
    \end{subfigure}
    \hfill
    \begin{subfigure}[t]{0.31\linewidth}
        \centering
        \includegraphics[width=\linewidth]{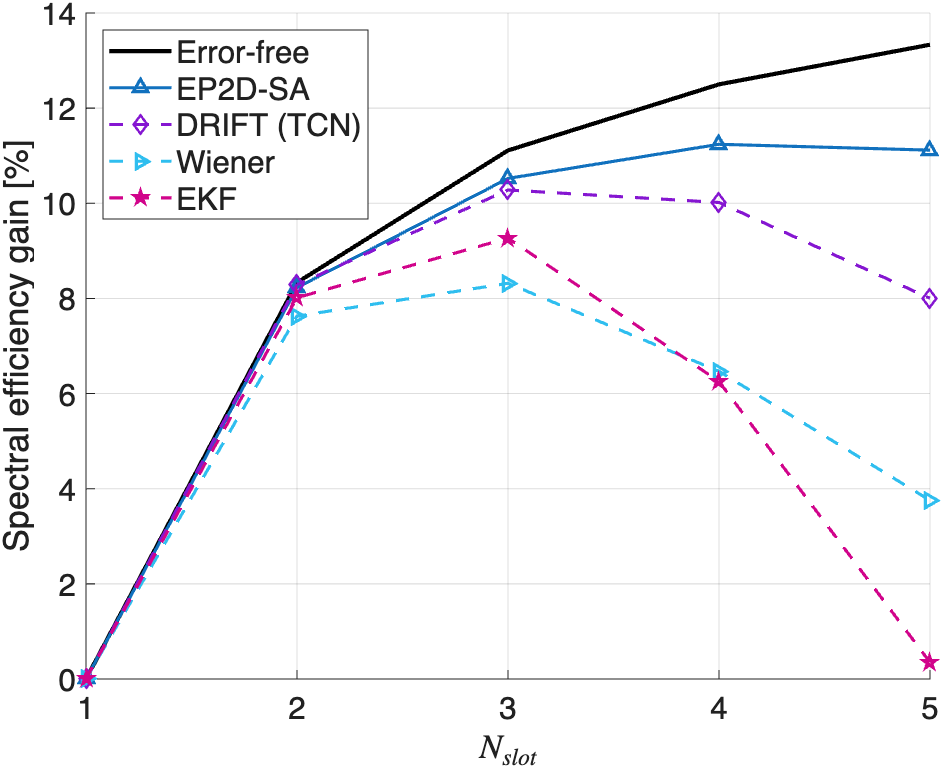}
        \caption{SE gain, D30}
        \label{fig:rob_se_d30}
    \end{subfigure}
    \caption{Link-level performance under mismatching training/test channel conditions (QPSK, $E_b/N_0=8$~dB).}
    \label{fig:robustness}
\end{figure*}
While the previous analysis fixes the operating point at $E_b/N_0=8$~dB, we now sweep the $E_b/N_0$ to identify the regime in which pilotless operation is beneficial with respect to conventional pilot-aided transmission. We include for this evaluation the pilot-based OFDM baseline considering both double (Est$\mathrm{_{P2}}$ label) and single (Est$\mathrm{_{P1}}$ label) DM-RS OFDM symbol allocations. The first case corresponds to the same pilot allocation considered in the bootstrap slots for prediction-based simulations, \textit{i.e.}, the configuration set for 3GPP evaluations in~\cite{bib:ts38.108}. In the second case, we halve the DM-RS overhead by removing the additional DM-RS position at OFDM symbol index 12 (1-based), maintaining a 5G NR PUSCH configuration. As the LS channel estimates with $\lvert \mathcal{I}_\pi \rvert=1$ are repeated in time through~\eqref{eq:pa_estimate}, the linear phase ramp due to the CFO would be left uncompensated. For this reason, we implement two CFO compensation schemes for this baseline:
\begin{itemize}
    \item \textbf{PA-DA}. The PA-DA channel estimate, defined in~\eqref{eq:da_estimate}, implicitly includes the phase ramp. Therefore, this scheme performs: 1) a PA channel estimation step; 2) an RE-wise equalization and hard decision; 3) the PA-DA channel estimation step; and 4) a second RE-wise equalization and hard decision. As processing remains local to each RE, the accuracy of the CFO compensation is limited; however, this also makes the scheme practical.
    \item \textbf{Decision-directed phase tracking (DDPT)}. This scheme iteratively demodulates each OFDM symbol starting from the DM-RS location. At each DDPT iteration: 1) the phase ramp slope is updated using the demodulated data symbols carried by the previous OFDM symbol (bootstrapped with DM-RS); 2) the REs carried by the current OFDM symbol are equalized evaluating the phase ramp at such symbol index; and 3) a hard decision is applied to equalized REs. After the forward pass is completed, the backward pass runs on the REs carried by OFDM symbols before the DM-RS, completing the resource grid coverage. Notably, this scheme provides SEs close to perfect CFO compensation in the considered scenarios; this comes at the expense of an iterative algorithm, which may introduce excessive latency.
\end{itemize}
Fig.~\ref{fig:se_ebn0} reports the SE achieved by the baselines and the best performing model, \textit{i.e.}, EP2D-SA, as a function of the $E_b/N_0$ for both QPSK and 16-QAM data symbols. Notably, the $N_{slot}=1$ curve does not exactly coincide with the Est$\mathrm{_{P2}}$ baseline at every $E_b/N_0$, despite both considering no transmission of pilot-free slots: for QPSK-modulated data, the refined channel matrix leads to improved equalization and, thus, lower BLER and higher SE gains between $0$ and $4$~dB of $E_b/N_0$ (Fig.~\ref{fig:se_qpsk}); conversely, Fig.~\ref{fig:se_16qam} suggests that first slot refinement is less accurate than LS estimation, thus leading to minor losses. Interestingly, in this case the refinement branch decoder could be turned off for the first iteration to save on computational complexity. At $N_{slot}=2$, EP2D-SA achieves SE levels comparable to the DDPT-based baseline (dash-dotted curve) at medium to high $E_b/N_0$: with the two schemes operating under the same effective overhead reduction, the SE can only be improved through the channel estimates' accuracy. In this case, the iterative CFO compensation algorithm is enough to compensate the phase drift even with the more sensitive $16$-QAM modulation. It is worth noting that the practical PA-DA algorithm (dotted curve), on the other hand, results in a small SE deterioration with respect to DDPT with QPSK data symbols and an SE loss with respect to the Est$\mathrm{_{P2}}$ baseline with $16$-QAM. At medium to high $E_b/N_0$ working points, the gap between prediction and estimation widens monotonically with $N_{slot}$ as the one-time pilot overhead is amortized over more slots, consistent with the trends observed in Fig.~\ref{fig:c5_segain}; in particular, EP2D-SA improves over every baseline for $N_{slot}\geq 3$. At the highest considered $E_b/N_0$ level and $N_{slot}$ value, the EP2D-SA curve (green) saturates to about $1.20$~bit/s/Hz and $2.32$~bit/s/Hz for QPSK and $16$-QAM, respectively. In comparison, the PA-DA and DDPT algorithms for the Est$\mathrm{_{P1}}$ scenario achieve just under and above $\approx1.14$~bit/s/Hz for QPSK, respectively, and $2.06$ and $2.22$~bit/s/Hz for $16$-QAM, respectively. Finally, the pilot-aided baseline in the Est$\mathrm{_{P2}}$ scenario is overhead-limited to $1.06$~bit/s/Hz with QPSK and $2.05$~bit/s/Hz for $16$-QAM. We maintain the Est$\mathrm{_{P2}}$ scenario as a reference for the rest of this paper to maintain consistency with respect to 3GPP assumptions; nonetheless, it is worth noting that the proposed framework can be in any case applied to other DM-RS configurations, resulting in a potentially different achievable gain (\textit{e.g.}, $\Gamma_\%^{(EF)}(N_{slot}\rightarrow\infty)\approx7.7\%$ when $\lvert\mathcal{I}_\pi\rvert$ is reduced to $1$). 

\subsection{Robustness to Channel and Mobility Mismatch}
\label{subsec:robustness}
\begin{figure*}[t]
    \centering
    \begin{subfigure}[t]{0.31\linewidth}
        \centering
        \includegraphics[width=\linewidth]{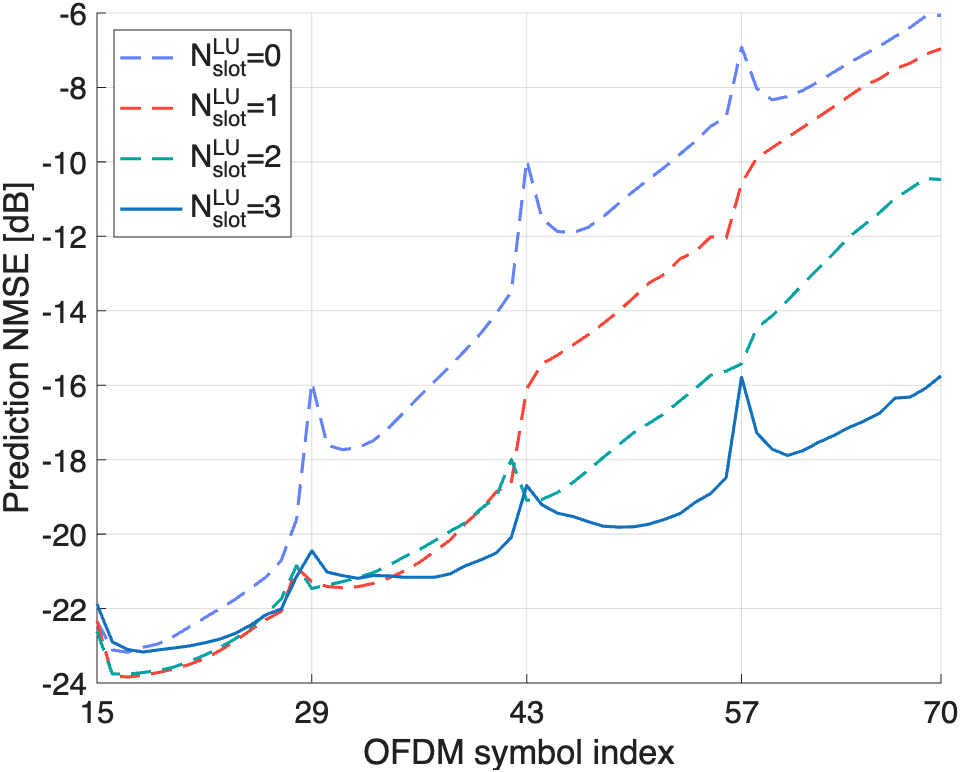}
        \caption{Prediction NMSE}
        \label{fig:unroll_nmse}
    \end{subfigure}
    \hfill
    \begin{subfigure}[t]{0.31\linewidth}
        \centering
        \includegraphics[width=\linewidth]{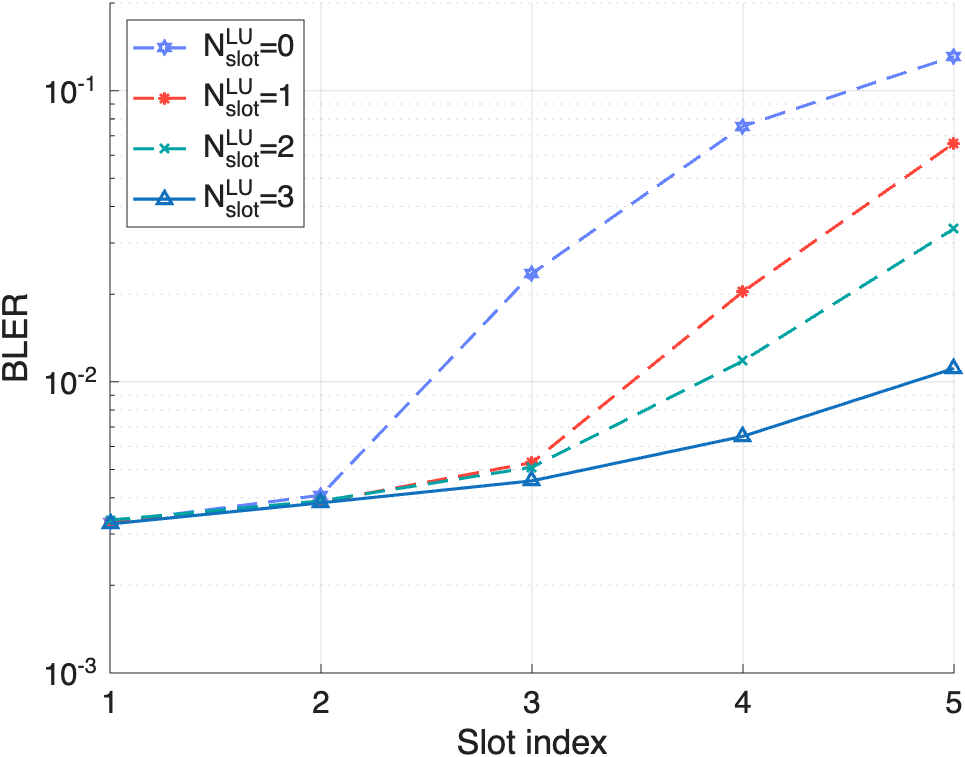}
        \caption{BLER}
        \label{fig:unroll_bler}
    \end{subfigure}
    \hfill
    \begin{subfigure}[t]{0.31\linewidth}
        \centering
        \includegraphics[width=\linewidth]{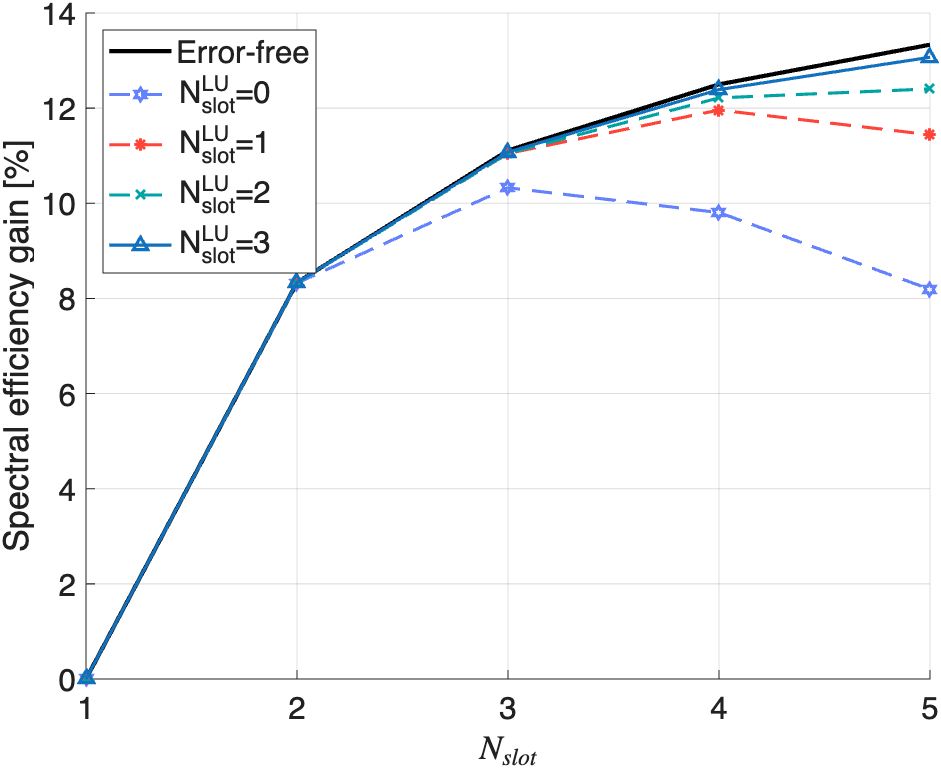}
        \caption{SE gain}
        \label{fig:unroll_segain}
    \end{subfigure}
    \caption{Effect of the number of unrolled slots during training $N_{slot}^{LU}$ on EP2D-SA (NTN-TDL-C, $5$~km/h, QPSK, $E_b/N_0=8$~dB).}
    \label{fig:unroll_ablation}
\end{figure*}
EP2D-SA is trained exclusively on NTN-TDL-C fading at $5$~km/h; however, the LEO satellite orbital movements and large coverage areas lead to different channel conditions being observed for different users, making it imperative to ensure that EP2D-SA can provide accurate predictions in different channel conditions. Due to the limited computational capabilities of the satellite payload, making on-board online learning frameworks impractical, we focus on the model's generalization capabilities. In this Section, the pre-trained EP2D-SA model is evaluated on three channel conditions unseen during training: NTN-TDL-C at $30$~km/h (C30), NTN-TDL-D at $5$~km/h (D5), and NTN-TDL-D at $30$~km/h (D30), with the latter introducing a mismatch in both power-delay profile \emph{and} mobility. We include in the evaluation the best performing DRIFT model, \textit{i.e.}, the TCN-based version, and the two classical benchmarks. It should be noted that the Wiener and EKF algorithms, by contrast to the learning-based predictors, are not tied to any distribution.
Fig.~\ref{fig:robustness} shows that a clear advantage of EP2D-SA over the classical benchmarks is maintained under every mismatched condition. Under C30, EP2D-SA's BLER at the 5th slot ($\approx2.6\times10^{-2}$) is between $4\times$ and $11\times$ lower than the considered benchmarks (Fig.~\ref{fig:rob_bler_c30}); furthermore, its SE gain consistently increases with $N_{slot}$ reaching $\Gamma_\%(5)\approx12.5\%$, while DRIFT barely passes the $11\%$ threshold and Wiener and EKF fall behind, peaking at $N_{slot}=3$ (Fig.~\ref{fig:rob_se_c30}). The same pattern holds under D5, with the richer multipath of the NTN-TDL-D profile raising the BLER floor for every predictor: EP2D-SA still reaches $\approx12.8\%$ of SE gain at $N_{slot}=5$ against the $9.3$-$10.2\%$ peak at $N_{slot}=3$ for Wiener/EKF and $\approx 11.5\%$ at $N_{slot}=4$ for DRIFT (Fig.~\ref{fig:rob_se_d5}). Similar trends can be observed at D30, the channel condition corresponding to the largest mismatch (Fig.~\ref{fig:rob_bler_d30} and Fig.~\ref{fig:rob_se_d30}). By $N_{slot}=5$, the Wiener and EKF benchmarks' BLERs exceed $2\times10^{-1}$ and $3\times10^{-1}$, respectively, and their SE gain collapses to $0.3$-$3.6\%$. DRIFT's BLER passes the $10^{-1}$ threshold by the 5th slot, achieving a peak SE gain of $\approx 10.3\%$ for $N_{slot}=3$. EP2D-SA's BLER stays below $10^{-1}$ and its SE gain remains above $10\%$ throughout, peaking at $\Gamma_\%(4)\approx11.2\%$, with only a marginal dip at $N_{slot}=5$. These results indicate that the proposed EP2D-SA receiver successfully generalizes to different channel statistics and mobility levels, rather than overfitting to the single training channel condition.

\subsection{Loop Unrolling Ablation}
\label{subsec:unroll_ablation}
We then isolate the contribution of loop unrolling on the EP2D-SA performance, varying only the number of unrolled slots from $N_{slot}^{LU}=1$ (\textit{i.e.}, training on a single refinement/prediction step as in DRIFT~\cite{bib:defilippo2026drift}) up to $N_{slot}^{LU}=4$, the value used for the main model whose performance was assessed in the previous Sections.
Fig.~\ref{fig:unroll_nmse} shows the unweighted prediction NMSE at $E_b/N_0=8$~dB for a varying number of unrolled slots $N_{slot}^{LU}$; in particular, the $N_{slot}^{LU}=4$ curve corresponds to the mesh plot in Fig.~\ref{fig:nmse_mesh} sliced at $E_b/N_0=8$~dB. At $N_{slot}^{LU}=1$, the discontinuity at each slot boundary is large and the NMSE reached by the end of the prediction horizon ($\approx-6$~dB) is far above its value just after the first refinement ($\approx-22$~dB), whereas increasing $N_{slot}^{LU}$ flattens this peak-to-peak degradation, with $N_{slot}^{LU}=4$ reaching just over $\approx-16$~dB at the same point. More in general, the plot shows that each increment in $N_{slot}^{LU}$ leads to a reduction in the NMSE slope and, thus, in error propagation.  This directly translates into BLER and SE gains (Fig.~\ref{fig:unroll_bler} and Fig.~\ref{fig:unroll_segain}): the BLER at slot index 5 with $N_{slot}^{LU}=1$ ($\approx1.3\times10^{-1}$) is more than $11\times$ that with $N_{slot}^{LU}=4$ ($\approx1.1\times10^{-2}$), and the corresponding SE gain peaks at $N_{slot}=3$ ($\approx10.5\%$) before decreasing to $\approx8.2\%$ by $N_{slot}=5$; $N_{slot}^{LU}=2$ and $N_{slot}^{LU}=3$ fall in between, monotonically approaching the $N_{slot}^{LU}=4$ curve as $N_{slot}^{LU}$ grows. The SE gain plot also suggests that further increasing the number of unrolled slots would lead to small to no further gains due to the diminishing returns coming from larger $N_{slot}$.

\subsection{Weight Tying Ablation}
\label{subsec:weightTyingAblation}
\begin{table}[t]
    \centering
    \caption{Effect of weight tying on EP2D-SA on BLER and SE gain (NTN-TDL-C, $5$~km/h, QPSK, $E_b/N_0=8$~dB). Values in bold are the best between the two models.}
    \label{tab:tying_ablation}
    \begin{tabular}{lccccc}
        \toprule
         & \multicolumn{5}{c}{Slot index $t$} \\
        \cmidrule(lr){2-6}
        $\mathrm{BLER}_t$ [$\times10^{-3}$] & $1$ & $2$ & $3$ & $4$ & $5$ \\
        \midrule
        Tied (EP2D-SA)  & $\mathbf{3.2}$ & $\mathbf{3.8}$ & $\mathbf{4.6}$ & $\mathbf{6.5}$ & $\mathbf{11.1}$ \\
        Untied          & $3.3$ & $3.9$ & $4.7$ & $8.0$ & $22.5$ \\
        \midrule
         & \multicolumn{5}{c}{Number of slots $N_{slot}$} \\
        \cmidrule(lr){2-6}
        $\Gamma_\%(N_{slot})$ [\%] & $1$ & $2$ & $3$ & $4$ & $5$ \\
        \midrule
        Tied (EP2D-SA)  & $\mathbf{0.04}$ & $\mathbf{8.34}$ & $\mathbf{11.08}$ & $\mathbf{12.39}$ & $\mathbf{13.07}$ \\
        Untied          & $0.03$ & $8.33$ & $11.07$ & $12.34$ & $12.76$ \\
        Error-free      & $0$ & $8.33$ & $11.11$ & $12.50$ & $13.33$ \\
        \bottomrule
    \end{tabular}
\end{table}
We also investigate the contribution of weight tying the refinement and prediction decoder branches. To this end, we train a copy of EP2D-SA in which the two branches of~\eqref{eq:arch_out} employ two independent decoders, \textit{i.e.}, $g_D(\cdot;\boldsymbol\theta_D^{(E)})$ for $\mathbf{L}_t$ and $g_D(\cdot;\boldsymbol\theta_D^{(P)})$ for $\mathbf{L}_{t+1}$, sharing the architecture of Section~\ref{subsec:decoder} but not its parameters, while every other training setting is left unchanged. Untying the decoders does not alter the inference cost, since the decoder is evaluated twice per step in both cases, but it doubles the decoder's share of the total parameter count and physical on-chip footprint (the same physical decoder cannot be reused for estimation and prediction). Table~\ref{tab:tying_ablation} compares the two models in the same setting of Fig.~\ref{fig:c5_results}, \textit{i.e.}, QPSK data symbols, $E_b/N_0=8$ dB, and NTN-TDL-C fading. Over the first three slots, the two models are practically indistinguishable, with absolute BLER and SE gain differences within $10^{-4}$ and $0.01$ percentage points, respectively, both tracking the error-free bound~\eqref{eq:se_gain_ef}. Notably, both models slightly exceed the error-free SE gain at $N_{slot}=1$ (and the tied model also at $N_{slot}=2$). This is because~\eqref{eq:se_gain_ef} assumes zero BLER for both the pilotless and the pilot-based systems, whereas $\Gamma^{(E)}$ in~\eqref{eq:se_gain} is computed with the actual BLER of the estimation-based receiver. As already observed in Section~\ref{subsec:se_ebn0}, the EP2D-refined CFR leads to a slightly lower BLER than the unrefined PA estimate at the first slot, yielding $\Gamma_\%(1)>0=\Gamma_\%^{(EF)}(1)$. The gap opens as the prediction horizon grows: the untied model's BLER is $\approx1.2\times$ higher at slot index $4$ and $\approx2\times$ higher at slot index $5$ ($2.25\times10^{-2}$ against $1.11\times10^{-2}$). As a consequence, the SE gain of the untied model at $N_{slot}=5$ drops to $12.76\%$, \textit{i.e.}, $0.57$ percentage points below the error-free bound, against the $0.26$ points of the tied model. The fact that the two models differ only at the latest slots, where error propagation through the pilotless loop is strongest, suggests that weight tying acts as a regularizer of the recursion: as the same decoder maps both $\mathbf{L}_t$ and $\mathbf{L}_{t+1}$ back to the CFR domain, the predictor is constrained to generate latent representations that lie in the same space as the encoder's output, thus limiting the drift of the predicted latents across slots. Weight tying therefore halves the decoder parameters while also improving long-horizon link-level performance.

\subsection{Computational Complexity}
\label{subsec:complexity}
We continue the analysis by quantifying the inference cost behind the link-level results. We first measure every predictor in MAC operations, counting only the dominant trainable layers (convolutional, recurrent, and attention projections). Because every layer in the EP2D architecture processes each PRB independently along the subcarrier axis, their MAC count scales exactly linearly with $N_{PRB}$. The classical predictors of Section~\ref{sec:results}-\ref{subsubsec:classical_bench} operate independently per subcarrier and therefore scale linearly with $N_{PRB}$ as well. Conversely, both DRIFT models are limited by their architecture, making them applicable on multiples of 4 PRBs only.

For a 2D convolutional (Conv2D) layer with kernel size $k_h\times k_w$ bringing from $C_{in}$ to $C_{out}$ channels, applied over an $S_h\times S_w$ output (PW-Conv are the special case $k_h=k_w=1$), we evaluate the number of MACs as:
\begin{equation}
    MAC^{(\text{Conv2D})} = S_h S_w k_h k_w C_{in} C_{out}.
    \label{eq:mac_conv}
\end{equation}
For an LSTM layer with input size $C_{in}$, hidden size $C$, applied over a sequence of length $L$, and for a single-head self-attention layer with key/query/value dimension $d$, input channels $C$, and sequence length $L$ we have:
\begin{align}
    MAC^{(\text{LSTM})} &= LC(4C_{in}+4C+3), \\
    MAC^{(\text{SA})} &= 2Ld(2C+L),
    \label{eq:mac_lstm_sa}
\end{align}
respectively. Applying~\eqref{eq:mac_conv}-\eqref{eq:mac_lstm_sa} with $L=N_{sym}^{slot}=14$ and the channel counts and kernel sizes of Section~\ref{sec:architecture} ($C_1=4$, $C_2=8$, $C_{FFN}=16$, $d=4$), the shared encoder-decoder backbone (including one encoder and two decoder evaluations) costs $30{,}016$ MACs/PRB for every EP2D variant, and each predictor adds $7{,}840$ (EP2D-SA), $7{,}504$ (EP2D-LSTM), or $8{,}960$ (EP2D-TCN) MACs/PRB. The classical Wiener and EKF predictors cost $9{,}500$ and $112{,}500$ MACs/PRB, respectively. For the DRIFT baselines, we use the figures already reported in~\cite{bib:defilippo2026drift} ($\approx16$k MACs for the shared refinement stage and $\approx155$k/$138$k MACs for the TCN/CNN-LSTM predictor stage at $N_{PRB}=4$).

\begin{table}[t]
    \centering
    \caption{Computational complexity in MACs for one inference step ($N_{PRB}=4$) and parameters count. Values in bold are the lowest for the corresponding algorithm category.}
    \label{tab:complexity}
    \begin{tabular}{lcccc}
        \toprule
        \multirow{2}{*}{Model} & \multicolumn{3}{c}{MACs} & \multirow{2}{*}{Parameters}\\
         & Shared backbone & Predictor & Total &  \\
        \midrule
        \multicolumn{2}{l}{\textit{EP2D}} \\
        EP2D-SA            & $120$k & $31$k  & $151$k & $1.7$k \\
        EP2D-LSTM           & $120$k & $30$k  & $\mathbf{150}$\textbf{k} & $\mathbf{1.6}$\textbf{k} \\
        EP2D-TCN            & $120$k & $36$k  & $156$k & $1.8$k \\
        \midrule
        \multicolumn{2}{l}{\textit{DRIFT~\cite{bib:defilippo2026drift}}} \\
        TCN  & $16$k  & $155$k & $171$k & $\mathbf{3.4}$\textbf{k} \\
        CNN-LSTM & $16$k  & $138$k & $\mathbf{154}$\textbf{k} & $5.7$k \\
        \midrule
        \multicolumn{2}{l}{\textit{Classical}} \\
        Wiener              & \multicolumn{2}{c}{--} & $\mathbf{38}$\textbf{k} & N/A \\
        EKF                 & \multicolumn{2}{c}{--} & $450$k & N/A\\
        \bottomrule
    \end{tabular}
\end{table}

We summarize in Table~\ref{tab:complexity} all figures scaled to $N_{PRB}=4$ for a direct comparison. All EP2D models fall within $150$k-$156$k MACs, similar to the CNN-LSTM-based DRIFT model ($154$k MACs) and $\approx20$k MACs lower than the TCN-based DRIFT variant, confirming that the methodological changes introduced with the EP2D architecture are able to provide improved SE gains without additional inference costs relative to DRIFT. Among the classical benchmarks, the EKF is the most expensive predictor evaluated, roughly $3\times$ the cost of any learned model, while the Wiener predictor is the cheapest of all (only $38$k MACs). Furthermore, all EP2D models come at under $2$k learnable parameters, cutting in about half the parameter count of DRIFT models, leading to an improved memory footprint. It is worth noting that untying the decoders' weights would raise all EP2D variants' parameters count by $\approx0.6$k parameters at unchanged MACs.

\subsection{Inference Latency and Power Consumption}
\label{subsec:latency}
Computational complexity and parameter count are only some of the critical factors for a DL model's suitability for on-board inference at the air interface. Indeed, power consumption related to DL inference should be kept at a minimum due to the limited on-board power availability for LEO satellites and scarce heat dissipation opportunities in space~\cite{bib:phiSat1}. At the same time, algorithms at the air interface should run at extremely short inference latencies. In particular, the slot duration, set to $T_{slot}=1$~ms under the considered numerology, represents the maximum inference latency for channel prediction in real time, \textit{i.e.}, a CFR prediction should be available in time for the upcoming slot to be processed. To this end, very-low-power system on a chip (SoCs) have been developed for efficient AI acceleration under tight SWaP constraints. In particular, the Intel Movidius Myriad 2 vision processing unit~\cite{bib:intelAccelerator} has recently been integrated in a satellite payload and tested in space in the $\Phi$-sat-1 mission, running a segmentation neural network at over 1T floating point operations per second (FLOPs) consuming only 1~W of power~\cite{bib:phiSat1}. Similarly, the authors in~\cite{bib:hardware} embedded the Greenwaves Technologies (GWT) GAP8 SoC, with a power envelope of 100~mW, on board of a nano unmanned aerial vehicle (UAV) with a 10~cm diameter to run a vision-based CNN model for autonomous navigation. The accelerator is able to run the 1.1M MACs model at 139 inferences/s, \textit{i.e.}, an inference latency of $\approx7.2$~ms, showing great potential for DL applications at the air interface. In light of this, we evaluate the inference latency of all EP2D models and benchmarks based on the following methodologies:
\begin{itemize}
    \item \textbf{On-board processing}. A rough estimate for on-board processing with the GWT GAP8 SoC is obtained for all DL models by linearly scaling the inference latency reported in~\cite{bib:hardware} based on the number of MACs of each model compared to the CNN employed by the authors. While this assessment does not account for real-world effects, \textit{e.g.}, the number of sequential operations, it provides insights into the link between the prediction models' MACs and the order of magnitude of their inference latency.
    \item \textbf{Off-the-shelf SoC}. A numerical evaluation of the 95\%-ile of the inference latency is executed on a MacBook Pro with a 12-core Apple M4 Pro SoC. After a short warmup phase, we run $10^5$ single-sample predictions (\textit{i.e.}, with unitary batch size for DL models) back-to-back, evaluating both learning-based and classical algorithms. To minimize the impact of overhead on inference latency, we reconstruct all EP2D and DRIFT models in Python with Keras~\cite{bib:keras}; then, we use the coremltools Python library~\cite{bib:coremltools} to convert the DL models into the Core ML format with FP32 precision. As quantization affects both latency and prediction accuracy, we leave the analysis on model compression through quantization for future works. Classical benchmarks are implemented in Python and run using the just-in-time compiler Numba~\cite{bib:Numba}.
\end{itemize}
\begin{table}[t]
    \centering
    \caption{Inference latency for one inference step ($N_{PRB}=4$). Reported figures for EP2D and DRIFT models include an estimated overhead of $\approx70$~\textmu s.}
    \label{tab:latency}
    \begin{tabular}{lcc}
        \toprule
        \multirow{2}{*}{Algorithm}                          & \multicolumn{2}{c}{Inference latency}                      \\
                                                        & GWT GAP8 (mean)        & Apple M4 Pro (95\%-ile) \\
        \midrule
        \multicolumn{2}{l}{\textit{EP2D}} \\
        EP2D-SA                                         & $\approx1.0$~ms   & $\approx100$~\textmu s          \\
        EP2D-LSTM                                       & $\approx1.0$~ms   & $\approx110$~\textmu s          \\
        EP2D-TCN                                        & $\approx1.0$~ms   & $\approx110$~\textmu s          \\
        \midrule
        \multicolumn{2}{l}{\textit{DRIFT~\cite{bib:defilippo2026drift}}} \\
        TCN                                             & $\approx1.1$~ms                     & $\approx140$~\textmu s          \\
        CNN-LSTM                                        & $\approx1.0$~ms   & $\approx140$~\textmu s          \\
        \midrule
        \multicolumn{2}{l}{\textit{Classical}} \\
        Wiener                                          & N/A                                 & $\approx30$~\textmu s \\
        EKF                                             & N/A                                 & $\approx100$~\textmu s                   \\
        \bottomrule
    \end{tabular}
\end{table}
We report in Table~\ref{tab:latency} the results of the inference latency assessments. Although being a rough estimate, the latency with the on-board processor may fit the OFDM slot duration constraint with the 100~mW power profile of the GWT GAP8 SoC. Indeed, all EP2D models meet the $1$~ms requirement, with EP2D-TCN being at the threshold; conversely, the TCN-based DRIFT model breaks the threshold by $\approx0.1$~ms. Clearly, such figures should only be treated as initial indications for real-time feasibility and should be confirmed by a real-world implementation. With the Apple M4 Pro SoC, sub-ms latency can easily be achieved, with EP2D-SA achieving an inference latency of $\approx100$~\textmu s and other EP2D models operating at an additional $\approx10$~\textmu s. DRIFT-based predictors increase such figure to $\approx140$~\textmu s, showing that the EP2D architecture advances not only prediction accuracy, but also compute time. The Wiener predictor runs the fastest among the considered algorithms, with an inference latency of just $\approx30$~\textmu s, while EKF slows down inference due to its single-step nature. It is worth noting that the M4 Pro SoC disables GPU acceleration for small Core ML models and tensors, \textit{i.e.}, inference with learning-based models runs only on the central processing unit (CPU). While we were able to reduce the overhead, we estimated with an empty DL model that a share of $\approx70$~\textmu s of inference latency can be attributed to Core ML only, included in the EP2D and DRIFT's figures reported in Table~\ref{tab:latency}; conversely, Numba adds only few \textmu s on top of the actual classical benchmarks' runtime. Therefore, after accounting for the overhead, the inference latency of EP2D models is comparable to that of the Wiener predictor, with the EKF algorithm lagging behind.

\begin{figure}[t]
    \centering
    \includegraphics[width=0.85\linewidth]{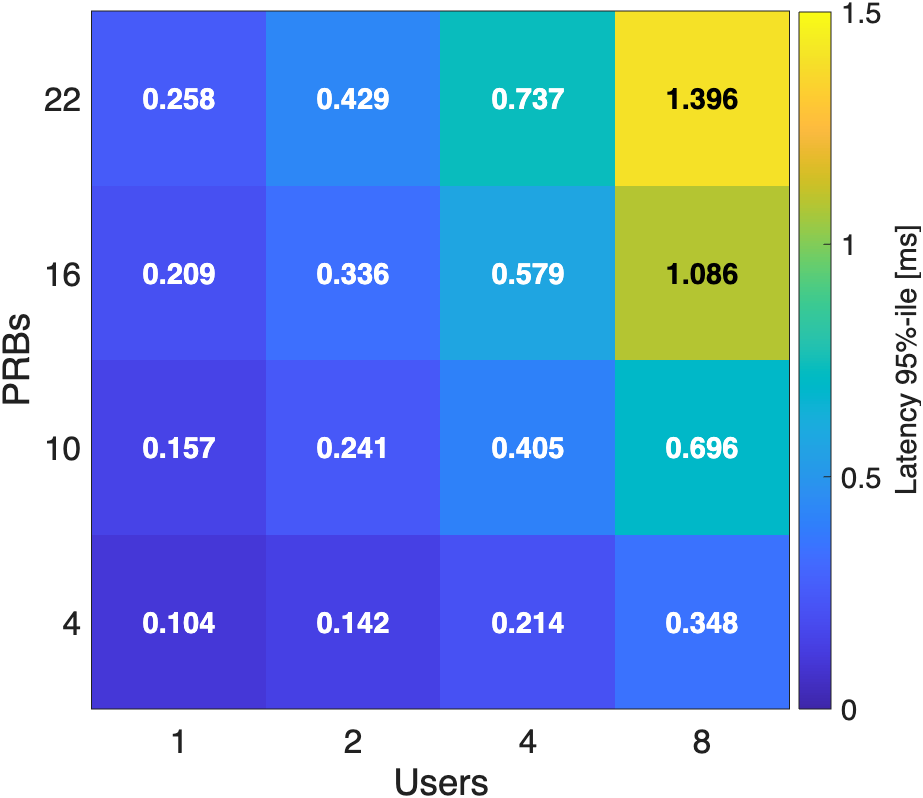}
    \caption{Inference latency 95\%-ile with the M4 Pro SoC using the EP2D-SA model versus $N_{PRB}$ and the number of batched users. Reported figures include an estimated overhead of $\approx70$~\textmu s.}
    \label{fig:latency}
\end{figure}

Focusing on EP2D-SA, we extend the analysis on the M4 Pro SoC to larger tensors, considering both higher $N_{PRB}$ values and multiple users' predictions stacked in the batch dimension. This reflects a more realistic scenario in which a single aNB schedules multiple users' PUSCH transmissions over distinct PRBs. We report in Fig.~\ref{fig:latency} the 95\%-iles of the inference latency for $N_{PRB}\in\{4, 10, 16, 22\}$ and up to 8 batched predictions. The figure shows that all considered PRB allocations meet the $1$ ms latency requirement for up to 4 users, while same does not hold true for 8 users with at least 16 allocated PRBs each. Notably, the largest tested configuration (\textit{i.e.}, $N_{PRB}=22$, 4 users) corresponds to a total bandwidth of 15.8 MHz allocated to PUSCH transmissions. Setting the numerology to $30$ kHz of subcarrier spacing would halve the slot duration (\textit{i.e.}, an inference latency deadline of $0.5$ ms), resulting in the 4 users scenario being limited to an allocation of 10 PRBs per user. Nonetheless, we stress the fact that these claims represent preliminary evaluations only, with realistic figures requiring real-world implementations, \textit{e.g.}, on a field programmable gate array (FPGA). Notably, the EP2D architecture allows parallel data flow through the predictor (to obtain the predicted latent tensor $\mathbf{L}_{t+1}$) and one decoder (to compute the refined channel estimate $\hat{\mathbf{H}}_t^{(E')}$): smart scheduling can thus reduce inference latency to the sum of the encoder latency, decoder latency, and the maximum between predictor and decoder latency, rather than the direct sum of the four blocks' contributions. Furthermore, parameter quantization and pruning may further reduce the overall inference latency.

\begin{figure}[t]
    \centering
    \includegraphics[width=0.85\linewidth]{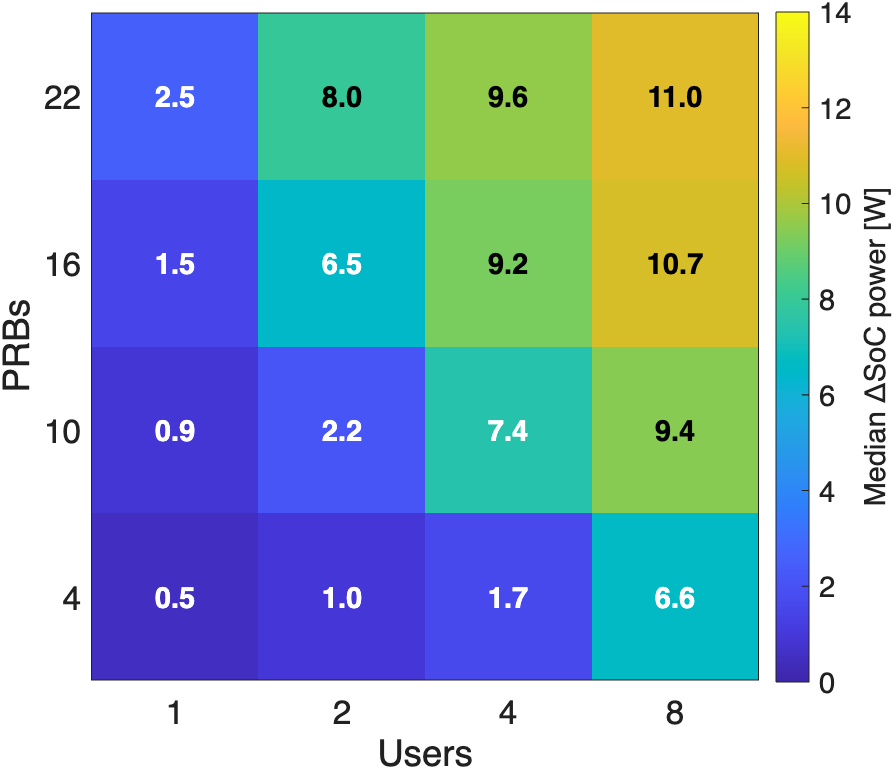}
    \caption{Measured median SoC power increase with the M4 Pro SoC using the EP2D-SA model versus $N_{PRB}$ and the number of batched users.}
    \label{fig:power}
\end{figure}

Finally, we report in Fig.~\ref{fig:power} the median SoC power draw increase over the idle state. The figures are obtained by running power measurements over a $30$ s long window during idle followed by a $30$ s long window while inference takes place. The SoC power draw is obtained by observing the SoC power sensor exposed by the M4 Pro SoC. The results show that allocations of up to 22 PRBs, regardless of how they are distributed among users, result in an SoC power increase under $3$ W. Notably, this is a result of the task being scheduled to the efficiency cores of the SoC; more complex tasks, \textit{i.e.}, inferences with increased $N_{PRB}$ and/or number of scheduled users, are processed on the performance cores instead, resulting in a steep increase of the SoC power draw. Nonetheless, all cases satisfying the $1$ ms threshold maintain the SoC power consumption increase under $10$ W over idle. While the M4 Pro SoC is not representative of space-grade hardware, this evaluation shows that the compact size of the EP2D architecture allows for efficient inference power scaling to bandwidths of tens of MHz.

\section{Conclusion}
\label{sec:conclusion}
This paper addressed the reduction of DM-RS overhead in 6G NTNs through channel prediction, where data is equalized by means of predicted CFRs, thus allowing the transmission of pilotless OFDM slots. We proposed an EP2D architecture that ties channel-estimation refinement and one-slot-ahead prediction together in a single, weight-tied backbone that can operate on CFRs spanning any number of PRBs. The model is fed by a differentiable soft-EM operator that turns received data symbols into a data-aided observation without requiring gradient-backpropagation-blocking hard decisions. Training unrolls the resulting inter-slot recursion and backpropagates through the soft-EM step under a curriculum over the unroll depth, so that the network is optimized under the pilotless conditions it is deployed in, thus minimizing error propagation between slots.

Among three architecturally matched predictor variants, EP2D-SA provides the best refinement/prediction accuracy, reducing the BLER by $5$-$22\times$ relative to the Wiener and EKF benchmarks at slot index 5, while reaching a spectral-efficiency gain of $13.1\%$ over pilot-based OFDM systems, within half a percentage point of the $13.33\%$ error-free curve. To ensure the proposed model did not overfit to the training dataset channel configuration, we evaluated the pre-trained model considering a higher UE speed and the unseen NTN-TDL-D power-delay profile. We show that EP2D-SA's capabilities translate well to channel configurations different from that seen during training, with it being the only algorithm able to consistently maintain the BLER under the 10\% threshold in all considered scenarios. Compared to the DRIFT architecture, EP2D has comparable complexity at half the learnable parameters count, while also providing improved SE gains and robustness. An ablation over the number of slots unrolled during training $N_{slot}^{LU}$ further shows that long-term prediction is attributable to loop unrolling: removing it leads to an $11\times$ higher BLER at slot index 5 than the fully unrolled model, while progressively deeper unrolling closes that gap. We further show that weight-tying such a small predictor guides training rather than restricting the model's capabilities, resulting in a $2\times$ lower BLER at slot index 5. This link-level performance comes at a very cheap price: every EP2D variant requires under $40$k MACs/PRB at inference and under $2$k parameters. This results in the EP2D models realistically targeting the $1$~ms slot-duration latency budget on representative low-power on-board accelerators, with the SA-based variant falling to a 95\%-ile inference latency of $\approx100$~\textmu s on tests performed on an off-the-shelf SoC. In particular, extended tests show that the same deadline can be met at the 95\%-ile when processing 15.8 MHz of PUSCH bandwidth distributed among 4 users, while median power consumption over idle remains under $10$ W.
Future research should aim at validating such figures on a hardware implementation (\textit{e.g.}, on an FPGA or dedicated very-low-power SoC) to remove framework-related overheads. Furthermore, scheduling techniques should be developed to optimize the number of consecutive pilotless slots to allocate, \textit{e.g.}, based on measured error rates or error vector magnitudes. EP2D models should also be tested on real measurements to evaluate the real-world SE gains achievable through channel prediction. Finally, one promising research area is the development of advanced DM-RS configurations tailored to channel prediction, balancing prediction accuracy and pilot overhead.

\section*{Acknowledgment}
This work was supported by 6G-NTN$^2$ Nexus project, which received funding from the Smart Networks and Services Joint Undertaking (SNS JU) under the European Union’s Horizon Europe research and innovation programme under Grant Agreement No 101287281. The views expressed are those of the authors and do not necessarily represent the project. The Commission is not liable for any use that may be made of any of the information contained therein.

\bibliographystyle{IEEEtran}
\bibliography{IEEEbib}

\end{document}